%% file: main.tex
\documentclass[a4paper,11pt]{article}
\usepackage{jinstpub} 

\usepackage{tikz}
\usetikzlibrary{arrows.meta, positioning, calc}

\newcommand \theia{\textsc{Theia}{}}
\newcommand \eos{\textsc{Eos}{}}
\newcommand \rp{\textsc{RAT-PAC-2}}
\newcommand \geant{\textsc{Geant4}}
\newcommand \sr{$^{90}$Sr}
\newcommand \y{$^{90}$Y}
\newcommand \zr{$^{90}$Zr}
\newcommand \ru{$^{106}$Ru}
\newcommand \rh{$^{106}$Rh}
\newcommand \pd{$^{106}$Pd}
\newcommand{\np}{$N^{\mathrm{p}}_\mathrm{hit}${}}
\newcommand{\nhit}{$N_\mathrm{hit}$}
\newcommand{\qtot}{$Q_\mathrm{total}$}
\newcommand{\Edep}{$E^{\mathrm{out}}_{\mathrm{dep}}$}

\title{\boldmath Novel self-triggering directional beta sources for the Eos experiment}

\include{authorlist}

\abstract{We present the design, construction, characterization, and initial deployment of a family of compact, self-triggering Directional Beta Sources developed for the Eos hybrid optical detector. Each source combines a sealed $^{90}$Sr or $^{106}$Ru disk source, low-$Z$ and metallic shielding, a collimating bore, and a scintillating-fiber gate read out by two silicon photomultipliers. Coincident fiber signals provide an external tag for betas directed toward the source aperture. Six sources with body diameters of 12\,mm, 20\,mm, and 30\,mm were constructed to investigate tradeoffs among collimation, tagged-event rate, shielding, and source-induced optical shadowing. \geant-based simulations predict that, after a truth-level exiting-energy requirement of 1.5\,MeV, most accepted betas are emitted within approximately $20^\circ$ of the source axis. Benchtop measurements give conditional fiber-trigger efficiencies of 40--80\% at the operating points selected for deployment. The Directional Beta Sources have been deployed in Eos in water, 1\% water-based liquid scintillator, and LAB with PPO at multiple positions and orientations. After event selection, tagged-event rates range from approximately 0.4--1.8\,Hz in water and 6--28\,Hz in 1\% water-based liquid scintillator, with estimated accidental-background fractions at or below 1.2\%. These results demonstrate a practical family of deployable sources for producing tagged beta samples with known positions and orientations and with well modeled angular and energy distributions in Cherenkov and hybrid optical detectors.}


\arxivnumber{}

\begin{document}
\maketitle
\flushbottom

\section{Introduction}

The ability to reconstruct the direction of charged particles is an important capability for a wide range of neutrino and rare-event experiments. Event-by-event directional information enables classification of solar neutrinos and coherent elastic neutrino--nucleus scattering, improves rejection of radioactive and cosmogenic backgrounds, enhances particle identification, and provides additional handles for reconstructing neutrino interactions. While water Cherenkov detectors have long exploited directional Cherenkov light for event reconstruction~\cite{SK,SNO,LSND,MiniBooNE}, recent advances in hybrid optical detector technologies seek to combine the complementary information provided by both Cherenkov and scintillation light. These detectors aim to simultaneously achieve excellent energy resolution, low detection thresholds, particle identification, and directional reconstruction, making them attractive for future neutrino, dark matter, and other rare-event searches.

Water-based liquid scintillator (WbLS) \cite{WbLS} and other hybrid detector media have emerged as promising technologies because they preserve prompt Cherenkov emission while providing substantially higher light yields through scintillation~\cite{CHESS1,CHESS2,THEIA}. Combined with advances in fast photodetectors, precision timing electronics, and reconstruction techniques, these detector media enable the separation of Cherenkov and scintillation light on an event-by-event basis, allowing optical detectors to simultaneously reconstruct event energy, event position, particle direction, and particle identity~\cite{BorexinoDirectional,SNODirectional}. These developments have generated considerable interest in hybrid optical detector concepts for future neutrino and rare-event experiments, where maximizing the information extracted from individual interactions is essential.

As detector capabilities continue to improve, calibration techniques must evolve accordingly. Conventional radioactive calibration sources have long provided essential measurements of detector energy response, position reconstruction, and detector stability, but they generally emit particles isotropically and therefore provide limited information for validating directional reconstruction algorithms on an event-by-event basis. As opposed to isotropic gamma sources whose directionality is smeared by Compton scattering, a directional calibration source capable of producing tagged charged particles with known emission direction, interaction time, and energy spectrum would provide a powerful new tool for benchmarking reconstruction algorithms. Such a source would also enable systematic studies of effects such as optical shadowing, scattering, and reconstruction biases that are difficult to isolate using conventional calibration techniques.

The \eos{} detector~\cite{EosConcept,EosDetector} is the first tonne-scale detector designed specifically to evaluate hybrid optical detector technologies for future large-scale neutrino experiments. \eos{} consists of an acrylic inner vessel that can be filled with approximately four-tonnes of water or equivalent WbLS / liquid scintillator and is instrumented with 239 photodetectors, including 204 fast-timing 8-inch Hamamatsu R14688-100 photomultiplier tubes. The detector provides a flexible platform for validating reconstruction algorithms, studying detector response, and evaluating novel target media and optical sensor technologies under realistic operating conditions. Results from \eos{} will help guide the development of future kilotonne-scale detectors such as \theia{}~\cite{THEIA}.

To address this need, we developed a family of compact, self-triggering directional beta sources capable of producing tagged, collimated beta particles, hereafter referred to collectively as the Directional Beta Sources. Six sources were constructed using \sr{} and \ru{} emitters in three housing geometries. Each source integrates a radioactive beta emitter, passive collimation, an internal scintillating-fiber trigger, and a compact waterproof housing suitable for deployment in liquid detectors. The integrated trigger identifies betas that pass through the fiber gate, providing a tagged sample from a known position and mechanical orientation, with angular and energy distributions characterized through simulation. Although developed for the \eos{} calibration program, the design is broadly applicable to optical detectors pursuing precision timing, directional reconstruction, detector response characterization, validation of advanced reconstruction techniques, and Cherenkov--scintillation separation in hybrid detectors.

In this paper, we describe the design and construction of the Directional Beta Sources, characterize their performance through laboratory measurements and Monte Carlo simulations, and describe their successful deployment in the \eos{} detector.

\section{The Directional Beta Sources}

\begin{figure}[htbp]
    \centering
    \includegraphics[width=.8\textwidth]{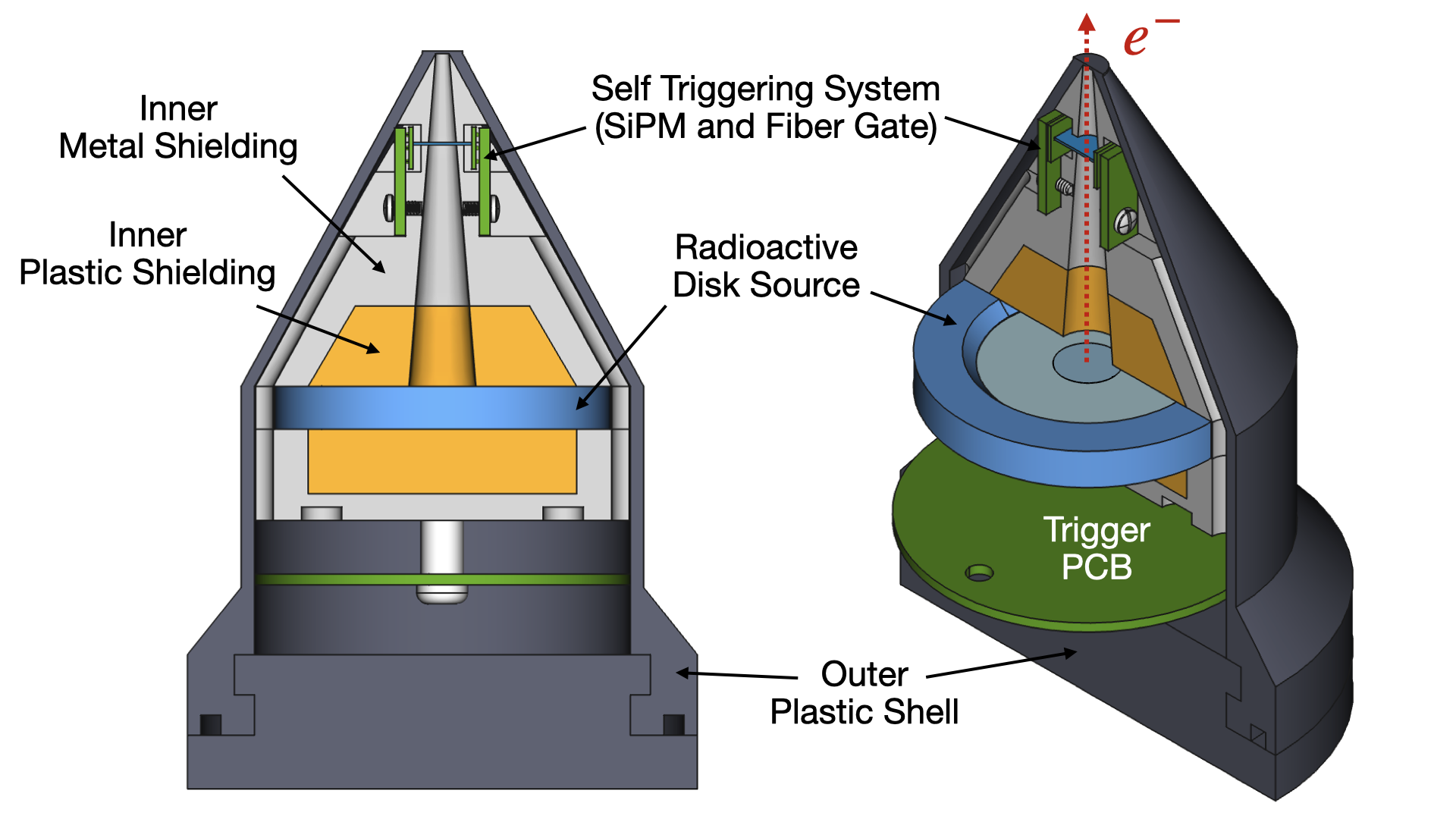}
    \caption{A schematic of the Directional Beta Source showing inner components. Omitted in this schematic is a 4\,mm diameter hole at the rear of the plastic shell that allows wires from the triggering electronics to exit the source.}
    \label{fig:DS_diagram}
\end{figure}

Six Directional Beta Sources were constructed using two beta-emitting isotopes and three source-body diameters. Each Directional Beta Source is a water-tight capsule containing a radioactive disk source, passive plastic and metal shielding, a collimating bore, a scintillating ``fiber gate,'' and compact trigger electronics. Betas passing through the fiber gate produce scintillation light that is detected by two silicon photomultipliers (SiPMs). SiPM pulses are sent to the trigger electronics at the rear of the capsule for signal processing. A schematic of one Directional Beta Source is shown in Figure~\ref{fig:DS_diagram}.

Two different beta emitting isotopes are used, \sr{} and \ru{}, purchased from Eckert and Ziegler \cite{EZ}. The isotopes emit betas with Q-values of 2.28\,MeV and 3.5\,MeV, respectively, from the $\beta^-$ decay of their daughter nuclides, \y{} and \rh{}. The \ru{} source emits nuclear gammas for 21.4\% of its decays. 8.1\% of decays emit a single 512\,keV $\gamma$ while 10.0\% are additionally accompanied by another 622\,keV $\gamma$.

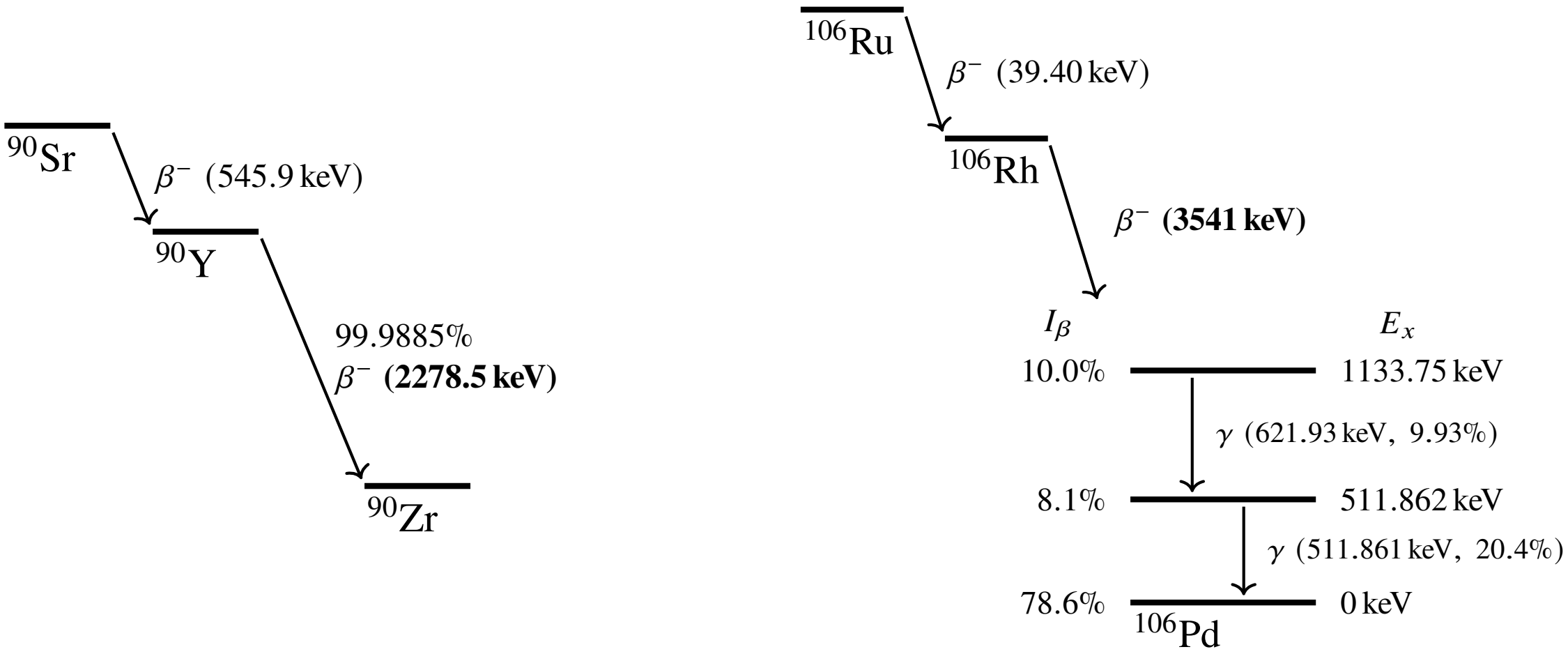
\begin{figure}[b!]
\centering

\begin{minipage}[c]{0.36\textwidth}
\centering
\resizebox{\linewidth}{!}{
\begin{tikzpicture}[
    x=1cm,
    y=1cm,
    arrow/.style={
        ->, black, shorten >=2pt, shorten <=2pt, thick
    },
    beta/.style={
        midway, right=4pt, font=\footnotesize,
        align=left, inner sep=2pt
    },
    isotope/.style={
        right=3pt, below=2pt, anchor=north west,
        inner sep=0pt
    }
]
    \draw[ultra thick]
        (0.0, 3.4)
        node[isotope] {\sr{}}
        -- (1.0, 3.4);

    \draw[ultra thick]
        (1.4, 2.4)
        node[isotope] {\y{}}
        -- (2.4, 2.4);

    \draw[ultra thick]
        (3.4, 0.0)
        node[isotope] {\zr{}}
        -- (4.4, 0.0);

    \draw[arrow]
        (1.0, 3.4) -- (1.4, 2.4)
        node[beta] {
            $\beta^- \;(545.9\,\mathrm{keV})$
        };

    \draw[arrow]
        (2.4, 2.4) -- (3.4, 0.0)
        node[beta] {
            $99.9885\%$\\[-1pt]
            $\beta^- \;$\textbf{(2278.5\,keV)}
        };
\end{tikzpicture}%
}
\end{minipage}
\hfill
\begin{minipage}[c]{0.5\textwidth}
\centering
\resizebox{\linewidth}{!}{
\begin{tikzpicture}[
    x=1cm,
    y=1.25cm,
    arrow/.style={
        ->, black, shorten >=2pt, shorten <=2pt, thick
    },
    beta/.style={
        midway, right=4pt, font=\footnotesize,
        align=left, inner sep=2pt
    },
    gamma/.style={
        midway, font=\scriptsize,
        align=center, inner sep=3pt
    },
    intensity/.style={
        left=4pt, font=\footnotesize,
        inner sep=2pt
    },
    energy/.style={
        right=4pt, font=\footnotesize,
        inner sep=2pt
    },
    heading/.style={
        font=\footnotesize,
        inner sep=1pt
    },
    isotope/.style={
        right=3pt, below=2pt, anchor=north west,
        inner sep=0pt
    }
]
    \draw[ultra thick]
        (0.0, 3.8)
        node[isotope] {\ru{}}
        -- (1.0, 3.8);

    \draw[ultra thick]
        (1.4, 2.8)
        node[isotope] {\rh{}}
        -- (2.4, 2.8);

    \draw[arrow]
        (1.0, 3.8) -- (1.4, 2.8)
        node[beta] {
            $\beta^- \;(39.40\,\mathrm{keV})$
        };

    \draw[arrow]
        (2.4, 2.8) -- (2.9, 1.5)
        node[beta] {
            \;\;$\beta^- \;$\textbf{(3541\,keV)}
        };

    \node[heading] at (2.5, 1.35) {$I_{\beta}$};
    \node[heading] at (5.8, 1.35) {$E_x$};

    \draw[ultra thick]
        (3.2, 1.0)
        node[intensity] {$10.0\%$}
        -- (5.0, 1.0)
        node[energy] {$1133.75\,\mathrm{keV}$};

    \draw[ultra thick]
        (3.2, 0.0)
        node[intensity] {$8.1\%$}
        -- (5.0, 0.0)
        node[energy] {$511.862\,\mathrm{keV}$};

    \draw[ultra thick]
        (3.2, -0.8)
        node[intensity] {$78.6\%$}
        node[isotope] {\pd{}}
        -- (5.0, -0.8)
        node[energy] {$0\,\mathrm{keV}$};

    \draw[arrow]
        (3.8, 1.0) -- (3.8, 0.0)
        node[gamma, right=3pt] {
            $\gamma\;(621.93\,\mathrm{keV}, \;9.93\%)$
        };

    \draw[arrow]
        (4.3, 0.0) -- (4.3, -0.8)
        node[gamma, right=3pt] {
            $\gamma\;(511.861\,\mathrm{keV}, \;20.4\%)$
        };
\end{tikzpicture}%
}
\end{minipage}

\caption{
Simplified decay schemes of the \sr{} and \ru{} isotopes used in the Directional Beta Sources. For the selected \rh{} branches, $I_{\beta}$ denotes the absolute beta-feeding intensity and $E_x$ the excitation energy in \pd{}. The percentages beside the gamma transitions are absolute gamma intensities per 100 \rh{} decays. Approximately 3.3\% of \rh{} decays feed other excited states not shown.  The decay energies and intensities shown are taken from Reference~\cite{NNDC_ENSDF}.
}
\label{fig:decay_scheme}
\end{figure}

\begin{figure}[t!]
    \centering
    \includegraphics[width=.9\textwidth]{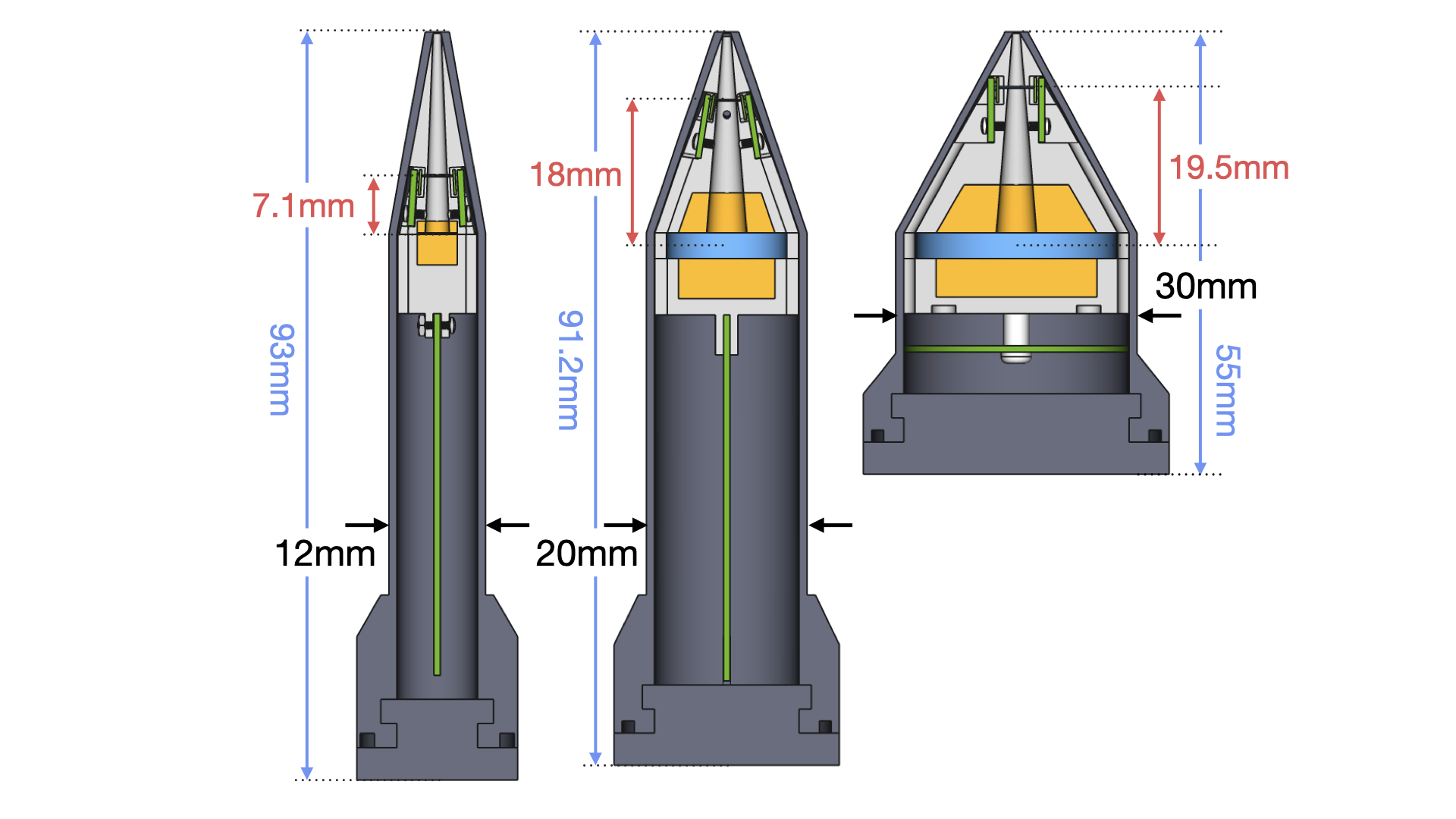}
    \caption{Cross-sectional view of the three Directional Beta Source sizes. Black text indicates the diameter of the main source body, blue text indicates the overall source length, and red text indicates the distance between the fiber gate and the active area of the radioactive disk source.}
    \label{fig:size_comparison}
\end{figure}

Most exiting betas travel less than a centimeter after exiting the source capsule. If the source is placed within a scintillating medium, a shadow is cast behind the source as scintillation light is produced. Contrary to real physics events that primarily rely on Cherenkov radiation for direction reconstruction, self-shadowing of deployed sources can provide additional directional information, biasing reconstruction results in hybrid detectors. While self-shadowing is largely inevitable, it is possible to isolate the effect from the shadow-free reconstruction by comparing measurements with varying amounts of shadowing. To accomplish this, three source sizes were constructed with body diameters of 30\,mm, 20\,mm and 12\,mm as shown in Figure~\ref{fig:size_comparison}. Each source size was primarily limited by the diameter of the radioactive disk source that it holds. With two identical copies of each size to house two different radioactive isotopes, this results in six independent copies of the source. The three sizes share the same overall design with adjustments to accommodate for the reduced amount of space available in smaller sources. The difference in design and performance between the three source sizes is discussed throughout this article.

\subsection{Mechanical Design}\label{sec:mechanical_design}

The Directional Beta Sources were designed with the following requirements:
\begin{itemize}
  \item Ensure material compatibility with planned target liquids such as WbLS.
  \item Allow source capsule to be opened for repairs and replacements, while ensuring water tightness when closed.
  \item Provide a tagged event rate of at least order 1\,Hz.
  \item Maximize collimation of exiting betas within practical limits.
  \item Minimize background events by ensuring sufficient shielding of betas, nuclear gammas, and Bremsstrahlung radiation.
\end{itemize}

\paragraph{Outer shell.}
A 1\,mm thick black Polyoxymethylene (POM) shell surrounds the constituent parts of the source. POM was chosen for its resilience and compatibility with WbLS, and the black color was chosen to minimize reflections. The front of the source capsule is conical to minimize optical shadowing. The front face of the POM shell is 3\,mm in diameter, which was considered to be the smallest practical size, accounting for a millimeter wide borehole front and a millimeter thick outer POM shell on each side. The thickness of the front face is reduced to less than 0.2\,mm to minimize energy loss and deflection of betas at exit. The measured thicknesses of the front faces of all constructed POM shells are shown in Table~\ref{tab:front_thickness}. The stopping power in POM for 1 to 3.5\,MeV betas is approximately 2.5\,MeV/cm. Hence, we expect betas to lose less than 0.05\,MeV as they pass through the front face of the POM shell.

\begin{table}[t!]
\centering
\caption{Thickness of the front tip of the POM shell, measured with a Mitutoyo QM-Height 600 Height Gauge to a precision of 0.0001".\label{tab:front_thickness}}
\smallskip
\renewcommand{\arraystretch}{1.15}
\setlength{\tabcolsep}{15pt}
\begin{tabular}{ccc}
\hline
Source Size&\ru{} source capsule&\sr{} source capsule\\
\hline
30\,mm&0.0065" (0.17\,mm)&0.0060" (0.15\,mm)\\
20\,mm&0.0055" (0.14\,mm)&0.0040" (0.10\,mm)\\
12\,mm&0.0071" (0.18\,mm)&0.0064" (0.16\,mm)\\
\hline
\end{tabular}
\end{table}

A bayonet-style locking mechanism and chemical-resistant Viton fluoroelastomer O-rings are used to ensure water tightness of the POM shell when closed. Several auxiliary cables with polytetrafluoroethylene (PTFE) jackets exit through a 4\,mm-diameter opening at the rear of the source. BONDiT B-45 two-part epoxy adhesive is used to attach the cables and seal the opening. Because POM and PTFE are difficult to bond, additional procedures were introduced to ensure durable bonding and water tightness. The surface of each PTFE cable was treated with FluoroEtch Safety Solvent to increase bondability, and the surface of the POM shell near the cable exit was sanded with medium-grit abrasive sheets. The compatibility of BONDiT B-45 with WbLS was tested for one month; no visible degradation of either the adhesive or WbLS was observed. A layer of Weld-On 40 acrylic adhesive was nevertheless applied to the outer surface of the cable exit as a precaution because its compatibility with WbLS has been tested more thoroughly.

The overall length of the POM shells for the 20\,mm and 12\,mm sources is increased to allow enough space for the triggering electronics, which needed to be longer in order to fit in a thinner source capsule. Consequently, the POM shells were too long and thin to be machined as one single piece. Instead, they were made in two pieces and joined together at the cylindrical portion of the shell using superglue. The outer surface of the seam was then welded together using a soldering iron to further ensure a strong bond and hermetic seal.

\begin{figure}[t!]
    \centering
    \includegraphics[width=.32\textwidth]{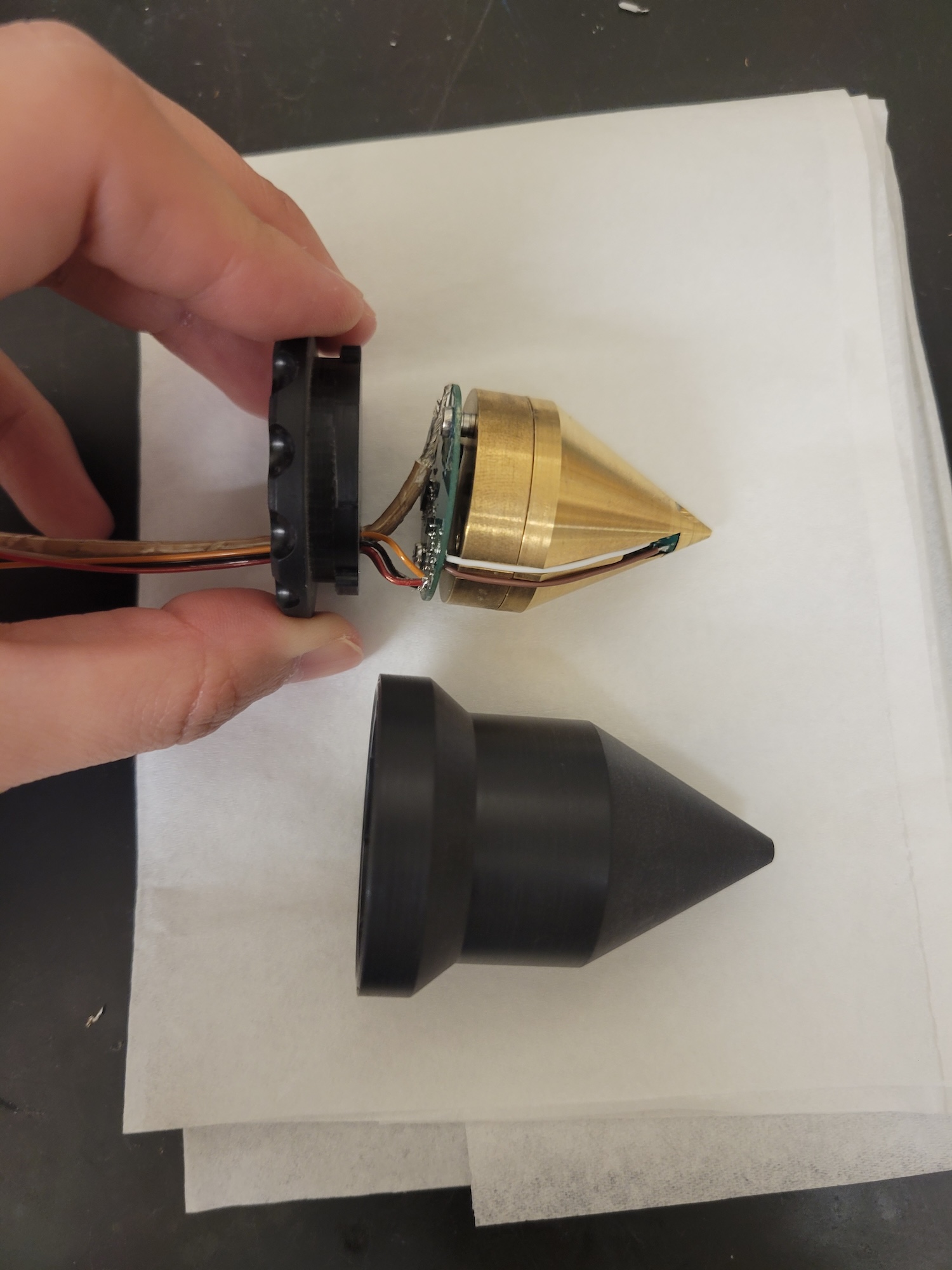}
    \includegraphics[width=.32\textwidth]{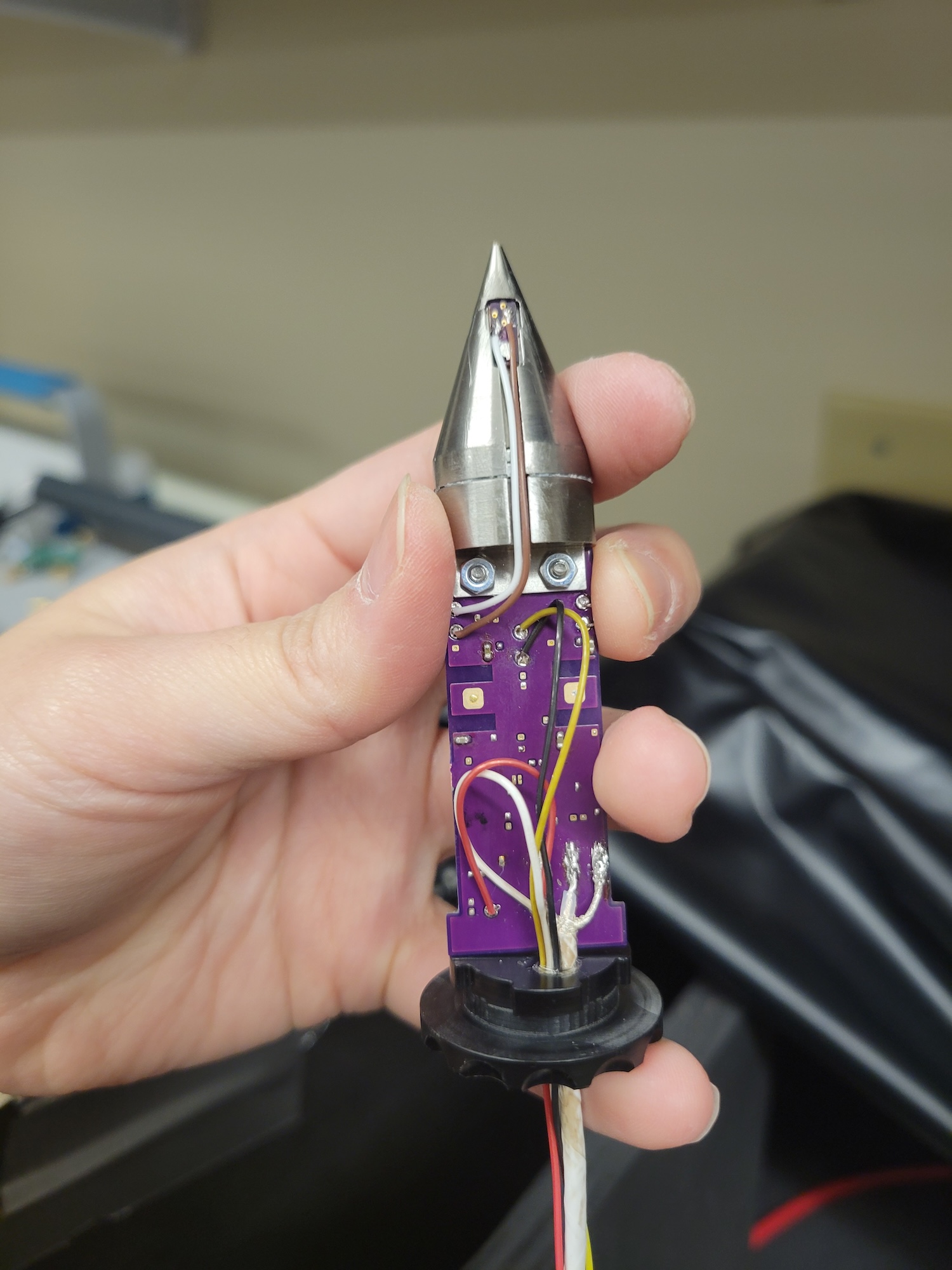}
    \includegraphics[width=.32\textwidth]{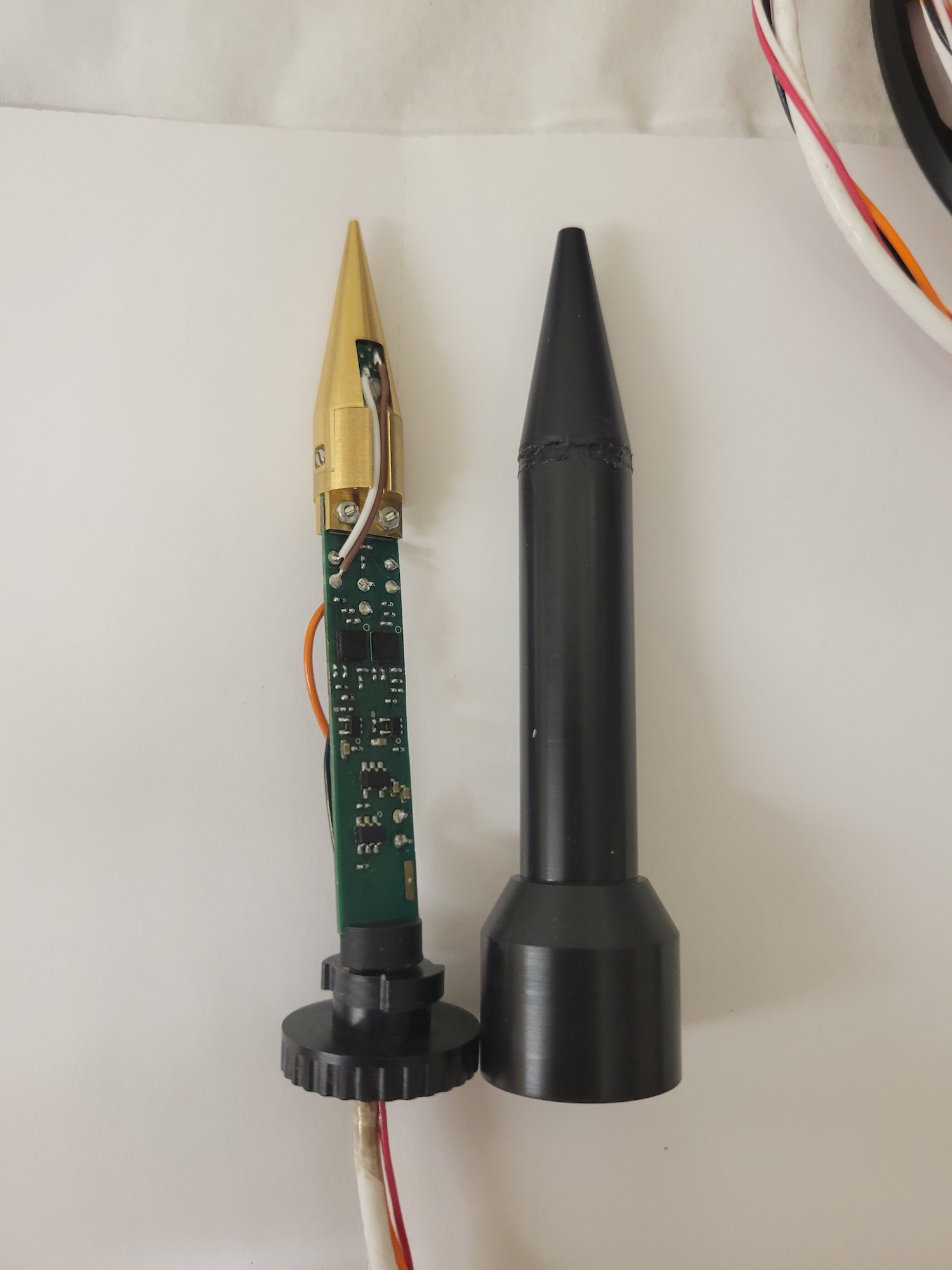}
    \caption{Internal structure of assembled Directional Beta Sources, (Left) 30\,mm, (Middle) 20\,mm, and (Right) 12\,mm sources.}
    \label{fig:internal_structure}
\end{figure}

\paragraph{Inner shielding.}
Inner metal shielding surrounds the radioactive isotope to prevent betas from escaping the source in unwanted directions. 360 brass (``free-machining'' brass) was chosen for its shielding power and ease of machining. For the 20\,mm source, EA17 tungsten alloy \cite{TungstenAlloy} was used instead to provide better shielding for a thinner source. However, we returned to brass for the 12\,mm source due to difficulty of machining tungsten. The shielding is constructed in multiple pieces to allow the insertion of the self-triggering system and the radioactive disk source. Two cavities exist for the SiPMs to be placed on either side of the borehole, and a narrow channel along the sides to allow wires to connect the SiPMs to the triggering electronics at the rear of the source, as shown in Figure~\ref{fig:internal_structure}.

Some betas are high enough in energy to produce a non-negligible amount of Bremsstrahlung radiation. For instance, 3.5\,MeV betas lose about 30\% of their energy through Bremsstrahlung radiation in tungsten and 11\% in brass \cite{NIST}. An innermost layer of plastic shielding was added to reduce the amount of Bremsstrahlung radiation by allowing betas to lose energy in a lower density material before traveling in metal. POM, the same material as the outer shell, was used for this inner plastic shielding. In POM, Bremsstrahlung radiation accounts for at most 2.5\% of energy loss of betas. About 1.5\,mm of tungsten or 3\,mm of brass is needed to shield betas with energies up to 3.5\,MeV. As such, the dimensions of the inner metal and plastic shielding were chosen to ensure at least 3\,mm of metal shielding, with plastic shielding occupying the remainder of the available space.

A borehole in the plastic and metal inner shielding allows betas to exit the source capsule in a collimated manner. A longer and thinner borehole allows for better collimation at the expense of event rate. The larger base of the borehole encompasses the entire active area of the radioactive disk source, 5\,mm in diameter (3\,mm for the 12\,mm source), to maximize the event rate. The top of the borehole remained at a smaller diameter of 1\,mm to improve collimation and minimize shadowing. A length of 25\,mm allowed for enough space for the self-triggering system to be placed along the borehole while keeping the expected event rate of order 1\,Hz.

\paragraph{Radioactive disk source.}
The 30\,mm and 20\,mm sources house radioactive disk sources where the activity is deposited between Mylar foil, held within a ring-shaped aluminum holder that is 3\,mm thick and 25\,mm, 15\,mm respectively in diameter. The active area is 5\,mm in diameter and nominal activity is 185\,kBq. The 12\,mm sources house disk sources of a different design, in which the activity is deposited between circular, 5\,mm-diameter Kapton films without a holder. Each has a 3\,mm diameter active area and a lower nominal activity of 37\,kBq. As a result, the 12\,mm sources have a narrower borehole with a 3\,mm diameter base, but also a notably lower event rate.

The diameter of the source body is limited primarily by the size of the disk sources. The final diameter of the source body includes a millimeter on each side from the outer POM shell and 1.5\,mm on each side for the cables from the SiPMs to run past the disk source to the trigger PCB at the rear of the shell. The 12\,mm source required an additional 2\,mm of space to be able to fit the self-triggering system alongside the borehole.

\begin{figure}[b!]
    \centering
    \includegraphics[width=.35\textwidth]{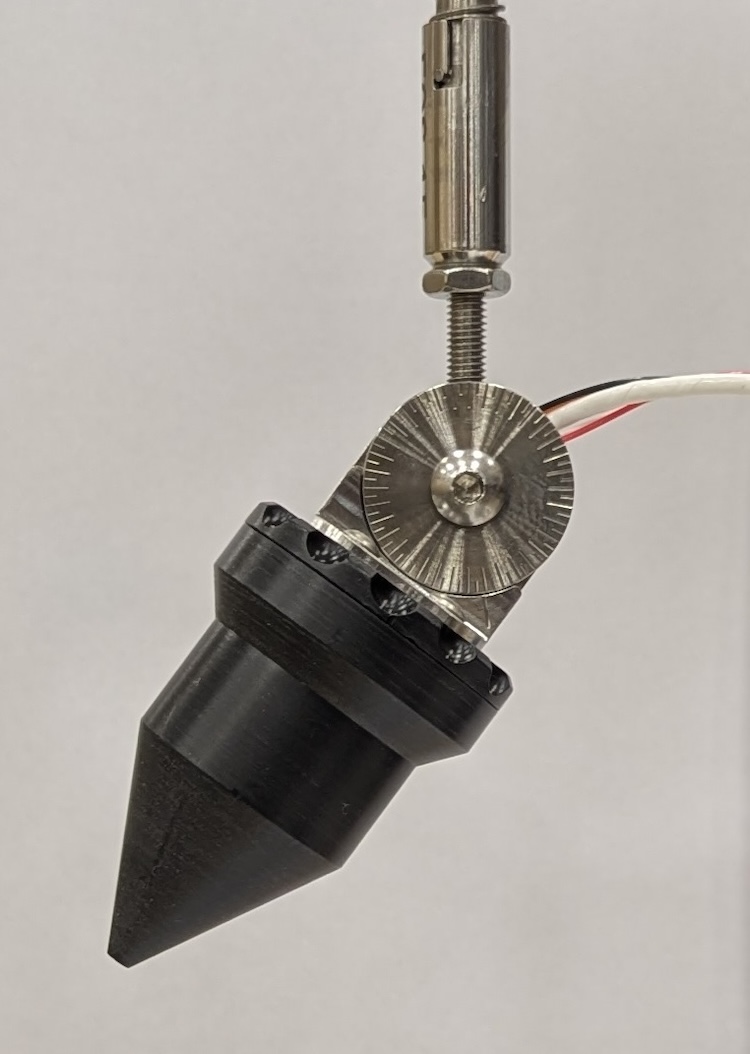}
    \qquad
    \includegraphics[width=.35\textwidth]{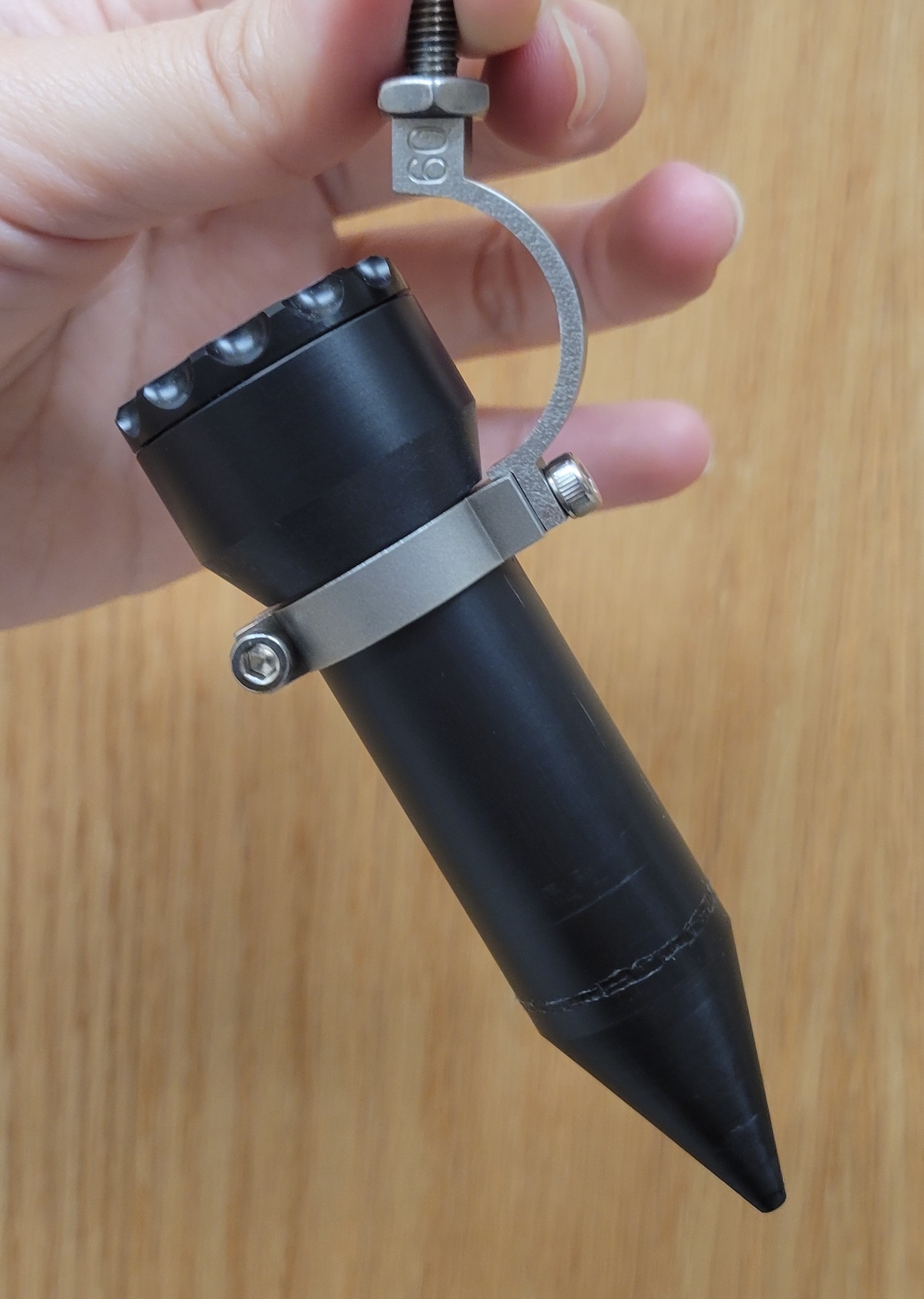}
    \caption{(Left) Assembled 30\,mm source with freely rotating stainless-steel connector. (Right) Assembled 20\,mm source with fixed angle stainless-steel connector.}
    \label{fig:DS_with_connector}
\end{figure}

\paragraph{Deployment mechanism.}
The calibration deployment mechanism of \eos{}, introduced in more detail in \cite{EosDetector}, includes a hermetically sealed source exchange chamber placed above the detector and a stainless-steel deployment rod. Calibration sources are attached to the deployment rod through a bayonet connection and can be deployed at different vertical positions along the center axis of the detector.
Custom 316 SS connectors were constructed to attach the Directional Beta Source to the \eos{} calibration deployment rod at selected polar angles. The connector for the 30\,mm source attaches to the back of the source capsule and is capable of freely rotating to any polar angle, as shown in Figure~\ref{fig:DS_with_connector}. The angle is secured by tightening the set screw in the center. The 20\,mm and 12\,mm sources required a more compact connector for their thinner source body, and an axis of rotation closer to the tip of the source to ensure that it can fit through the entrance into the \eos{} detector. The result is a fixed angle connector that consists of a clamp and a set of ``angled'' SS pieces. The clamp attaches around the cylindrical portion of the source capsule, and the angled pieces connect the clamp to the bayonet connector at selected polar angles.

\begin{figure}[t!]
    \centering
    \includegraphics[width=.44\textwidth]{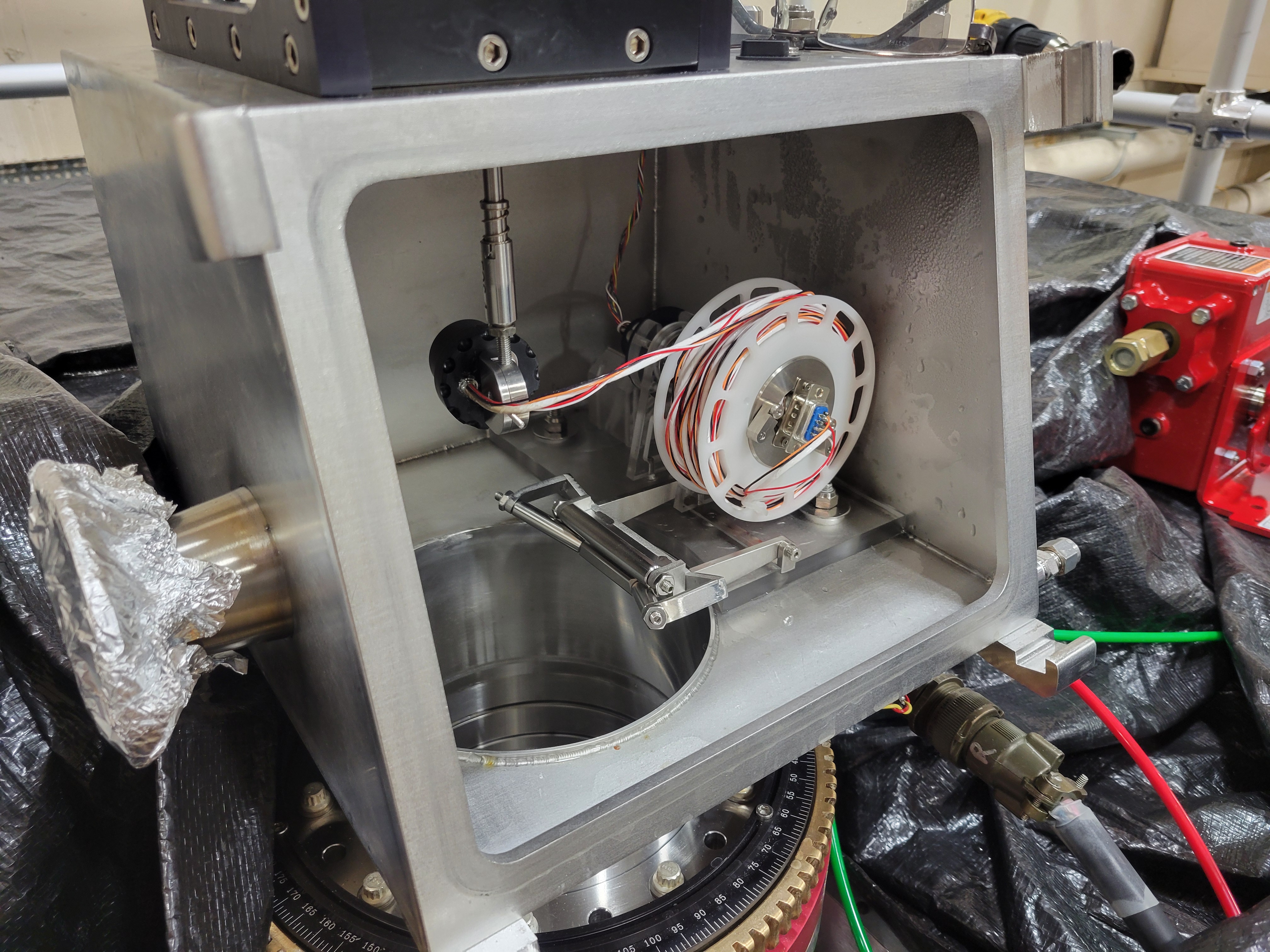}
    \includegraphics[width=.44\textwidth]{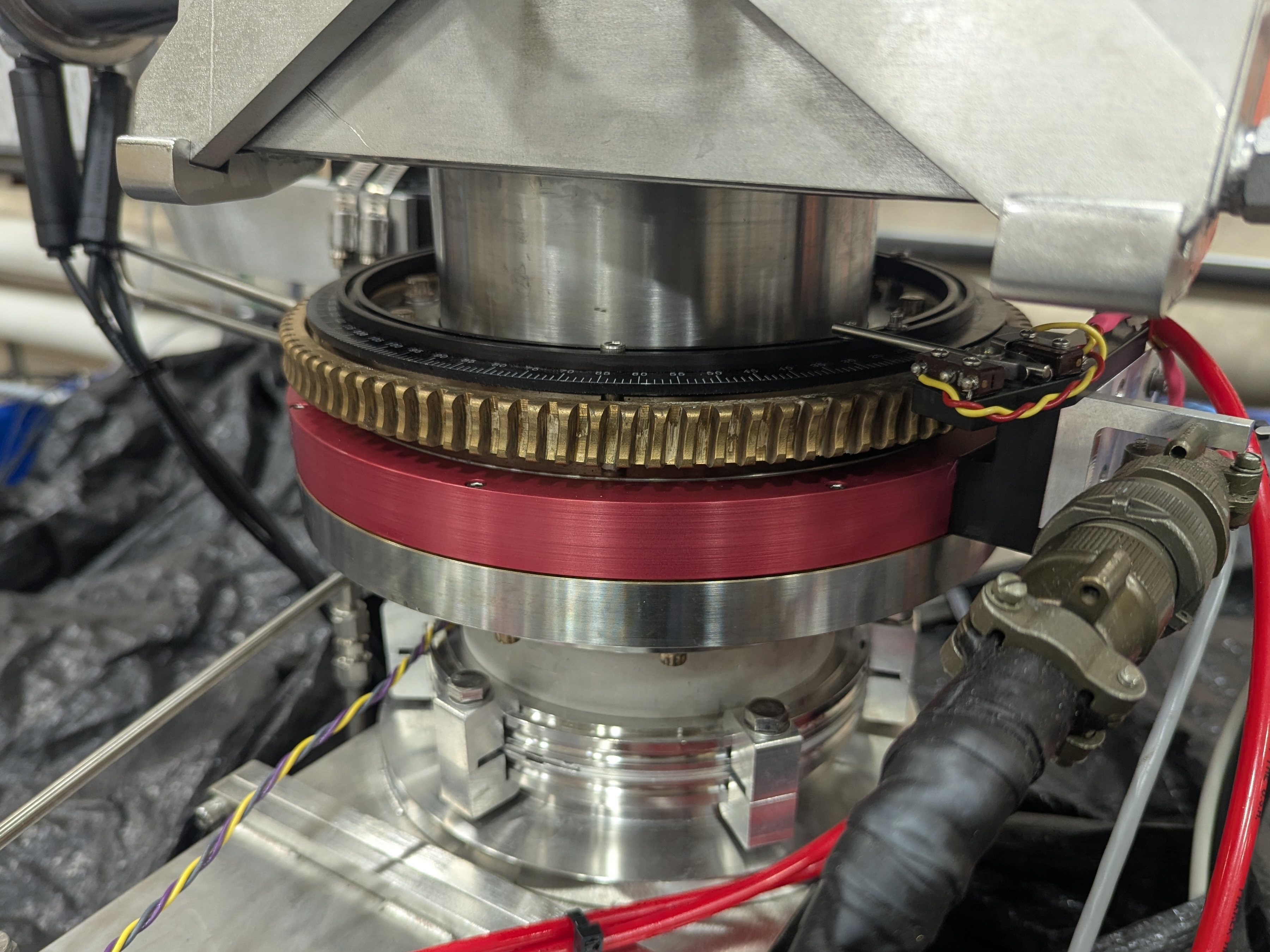}
    \caption{(Left) Directional Beta Source placed within the Eos source exchange chamber, with the spool system, slip ring and DB9 connection shown. (Right) Rotational flange at the bottom of the source exchange chamber, capable of rotating the entire calibration deployment system azimuthally.}
    \label{fig:source_chamber}
\end{figure}

A spool is attached within the calibration source exchange chamber and is used to collect the auxiliary cables that exit the Directional Beta Source. A slip ring and DB9 connectors connect the auxiliary cables to the power supplies and data acquisition system outside the source exchange chamber. A protractor on-site with a mock calibration deployment rod is used to measure the azimuthal angle of the Directional Beta Source with respect to the \eos{} detector. The source can additionally be rotated azimuthally through a rotational flange that rotates the entire calibration deployment system. The \eos{} source exchange chamber containing a Directional Beta Source and the rotational flange is shown in Figure~\ref{fig:source_chamber}.

\subsection{Self-triggering System}\label{sec:self_trigger_system}

\begin{figure}[b]
    \centering
    \includegraphics[width=.44\textwidth]{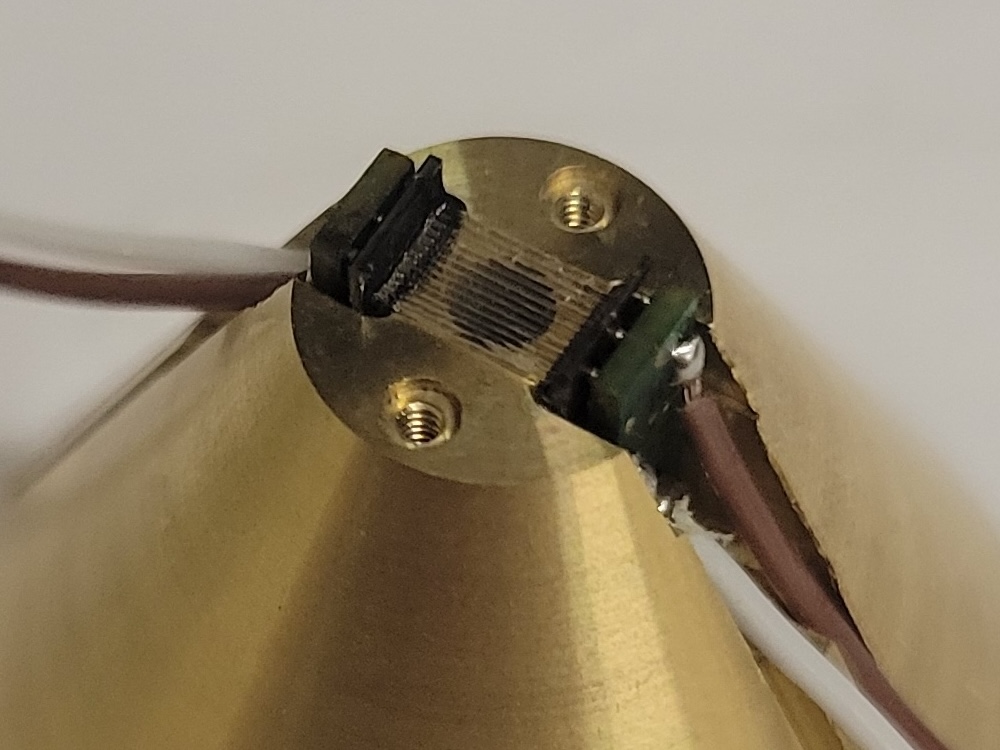}
    \includegraphics[width=.44\textwidth]{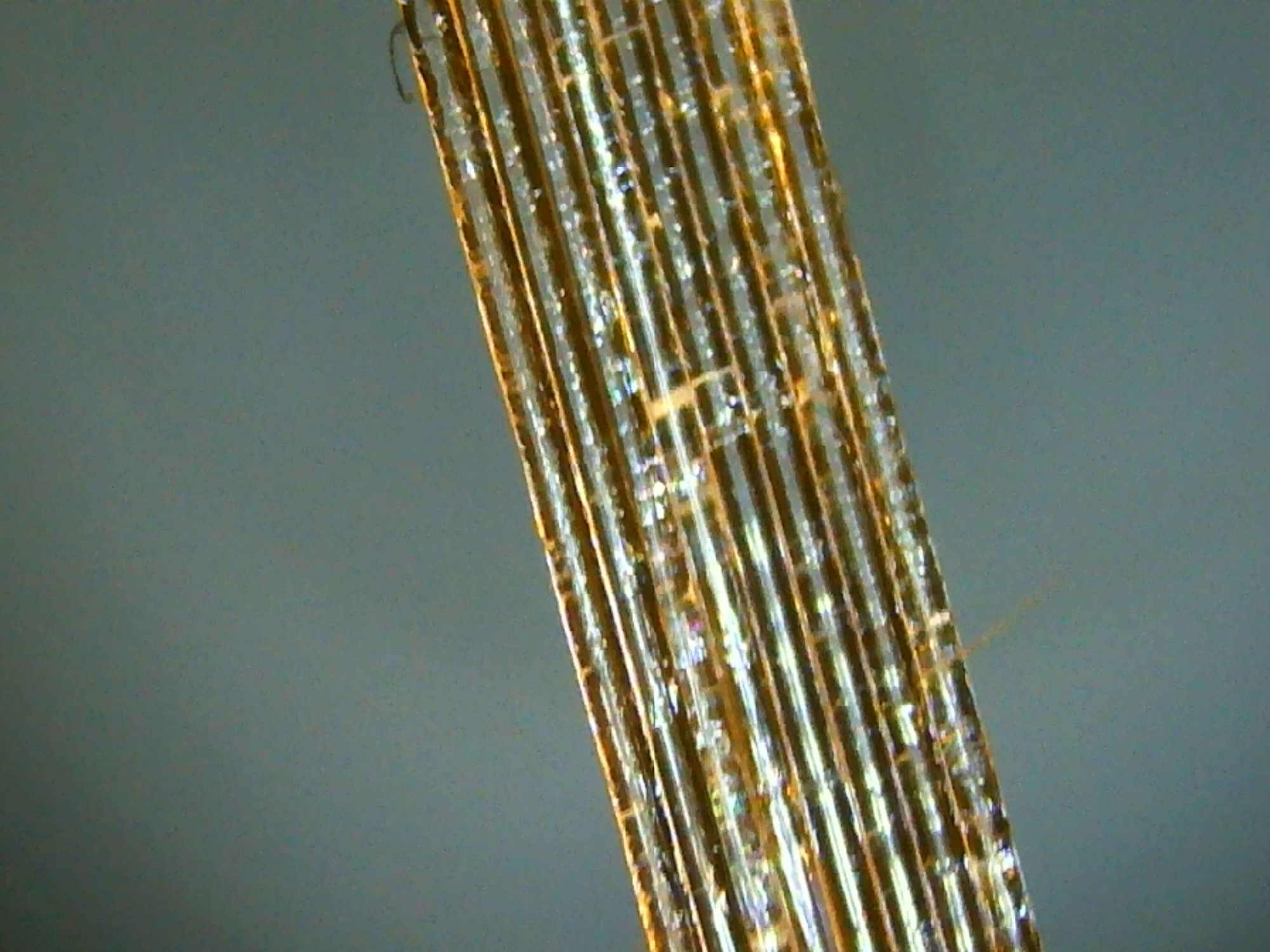}
    \caption{(Left) Self-triggering system during assembly, showing the fiber gate placed over the borehole and two SiPMs placed on either side of the fiber gate. The fiber gate is wedged between two separate brass pieces, which are attached together with screws. (Right) A microscope image of the fiber gate.}
    \label{fig:fiber_ribbon}
\end{figure}

The self-triggering system consists of a scintillating ``fiber gate'', two Broadcom AFBR-S4N33C013 SiPMs \cite{broadcom}, and a trigger PCB. The fiber gate is made by gluing scintillating fibers into a ribbon-like structure, as shown in Figure~\ref{fig:fiber_ribbon}. A Kuraray SCSF-78MJ 0.2\,mm diameter optical fiber \cite{kuraray} is tightly wound around two fixed rods, and FAA-03A Ribbon Forming Adhesive is applied onto the fibers. The fiber gate is then removed from the rods and cut to desired lengths. The fiber gate is placed across the borehole such that betas must travel through the scintillating fibers when exiting the source capsule, producing scintillation light. The scintillation light is detected by two SiPMs on either side of the fiber gate. EJ-550 Silicone optical grease is applied between the fibers and the detection surface of the SiPMs. Two sets of wires connect the SiPMs to the trigger PCB at the rear of the source, providing power for the SiPMs and sending the output SiPM pulses to the trigger PCB.

\begin{figure}[t]
\centering
\resizebox{\textwidth}{!}{%
\begin{tikzpicture}[
    font=\sffamily\scriptsize,
    block/.style={
        rectangle, draw, thick, minimum width=2.1cm, text width=1.9cm,
        minimum height=1.1cm, align=center, fill=blue!5, rounded corners=1pt
    },
    sipm/.style={
        rectangle, draw, thick, minimum width=1.3cm, text width=1.1cm,
        minimum height=1.1cm, align=center, fill=orange!10, rounded corners=1pt
    },
    logic/.style={
        rectangle, draw, thick, minimum width=2.1cm, text width=1.9cm,
        minimum height=1.4cm, align=center, fill=green!8, rounded corners=1pt
    },
    arrow/.style={-{Latex[length=2mm]}, thick}
]

\node[sipm]  (sipm1) {SiPM 1};
\node[block, right=0.5cm of sipm1] (amp1)  {AD8099\\Gain = 11};
\node[block, right=0.5cm of amp1]  (disc1) {ADCMP600\\Discriminator};

\node[sipm,  below=1.4cm of sipm1] (sipm2) {SiPM 2};
\node[block, right=0.5cm of sipm2] (amp2)  {AD8099\\Gain = 11};
\node[block, right=0.5cm of amp2]  (disc2) {ADCMP600\\Discriminator};

\node[logic, right=0.6cm of disc1, yshift=-1.2cm] (andgate) {SN74LVC1G08\\AND Gate};
\node[block, right=0.4cm of andgate] (buf) {SN74LVC2G17\\Schmitt Buffer};
\node[right=0.4cm of buf] (out) {Trigger Out};

\draw[arrow] (sipm1) -- (amp1);
\draw[arrow] (amp1) -- (disc1);
\draw[arrow] (disc1.east) -- ++(0.2,0) |- ($(andgate.west)+(0,0.3)$);

\draw[arrow] (sipm2) -- (amp2);
\draw[arrow] (amp2) -- (disc2);
\draw[arrow] (disc2.east) -- ++(0.2,0) |- ($(andgate.west)+(0,-0.3)$);

\draw[arrow] (andgate) -- (buf);
\draw[arrow] (buf) -- (out);

\end{tikzpicture}
}
\caption{Block diagram of the readout and trigger electronics. SiPM pulses are amplified (AD8099), discriminated (ADCMP600), combined in coincidence (SN74LVC1G08 AND gate), and buffered for transmission (SN74LVC2G17 Schmitt-trigger buffer). The nominal gain is 11~V/V, except for the 12\,mm sources, for which it is 21~V/V.}
\label{fig:trigger_electronics}
\end{figure}
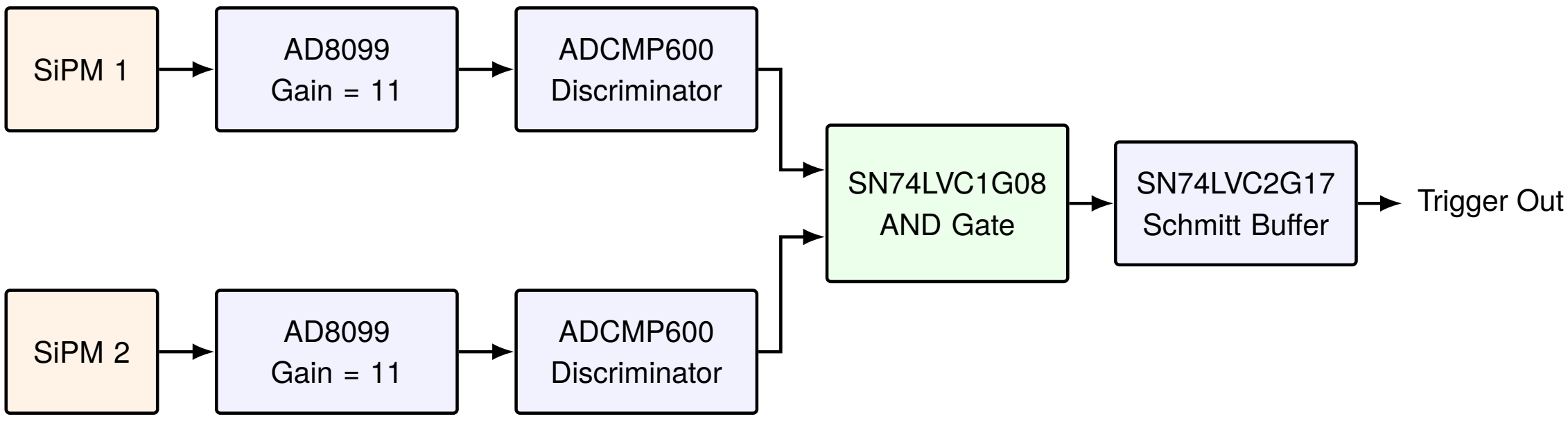

\begin{figure}[t]
    \centering
    \includegraphics[width=.7\textwidth]{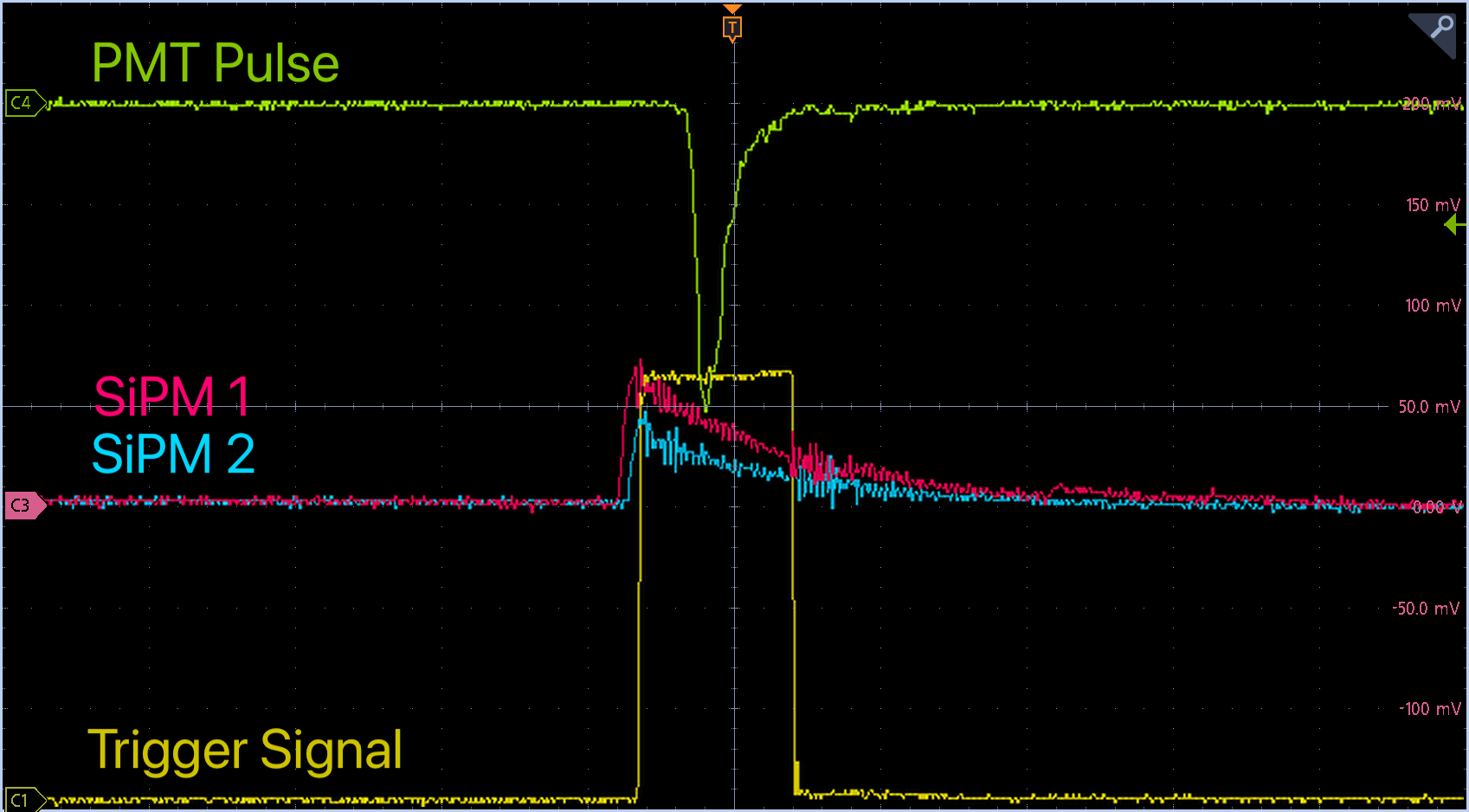}
    \caption{Oscilloscope screen showing SiPM pulses after amplification (pink, cyan) and the resulting coincidence signal (yellow). SiPM pulses shown are around 50\,mV tall, and the horizontal scale is 80\,ns wide per division (10 divisions total). The PMT pulse (green) is from the scintillation light from the beta after it exits the source capsule. This experimental setup is explained in more detail in Section~\ref{sec:triggering_efficiency}.}
    \label{fig:scope}
\end{figure}

The trigger PCB is responsible for producing a CMOS logic level signal at the coincidence of both SiPMs. The Directional Beta Sources were designed to operate at ambient temperature. While the individual dark count rate of each SiPM is of order MHz at room temperature, requiring a coincidence between both SiPMs substantially reduces the dark-rate contribution to the trigger rate. The trigger PCB circuit consists of two independent amplification and comparator circuits, one for each SiPM, and an AND gate to form a coincidence signal. A block diagram of the trigger PCB circuit is shown in Figure~\ref{fig:trigger_electronics}. The SiPM pulses are amplified by the AD8099 ultralow noise, high-speed operational amplifiers, configured to a non-inverting gain of 11~V/V (21~V/V for 12\,mm sources). The amplified pulses are compared against a fixed threshold voltage of 22\,mV (50\,mV) using ADCMP600 comparators. The discrimination threshold and gain were set empirically by benchtop characterization to optimize for escaping-electron triggering efficiency against the dark-rate induced false triggers. The discrimination signals are fed into a SN74LVC1G08, single 2-input positive AND gate, to form the coincidence pulse. An example of the SiPM pulses and resulting coincidence signal as seen on the oscilloscope is shown in Figure~\ref{fig:scope}. There was no explicit pulse-width shaping or discriminator deadtime setting applied to the trigger/coincidence signals, an aspect that can be improved for future iterations. Finally, the coincidence signal is buffered using a SN74LVC2G17 dual Schmitt-trigger buffer to better drive the trigger signal over the long cable needed to carry the signal out. The circuit uses $\pm$ 5~V DC and a 30 to 40~V supply to bias the SiPMs.

\section{Characterization}\label{sec:characterization}

\begin{figure}[b]
    \centering
    \includegraphics[width=.33\textwidth]{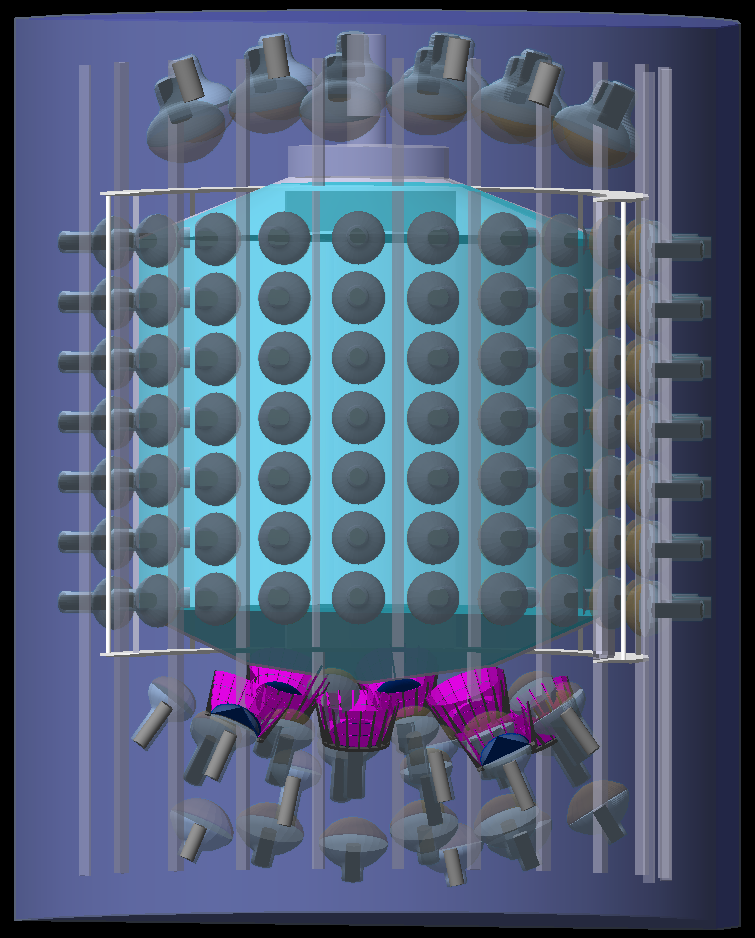}
    \qquad
    \includegraphics[width=.33\textwidth]{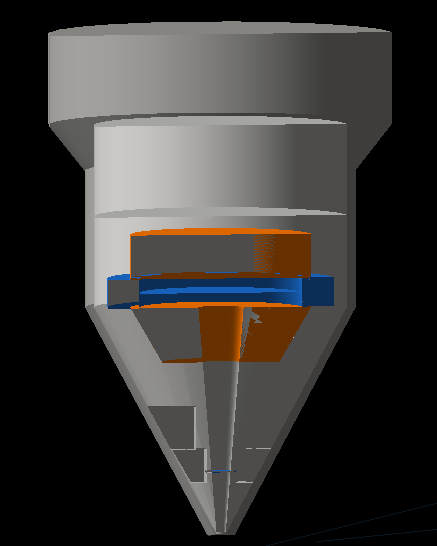}
    \caption{Visualization of the (Left) \eos{} detector and (Right) 30\,mm Directional Beta Source geometry implemented in \rp{}.}
    \label{fig:rat_geometry}
\end{figure}

Characterization of the Directional Beta Sources was performed through Monte Carlo (MC) simulations and laboratory measurements.
\rp{} \cite{ratpac-two}, an open-source simulation and analysis package based on \geant\ \cite{GEANT4}, was used to simulate the Directional Beta Sources. \rp{} provides a comprehensive simulation including physics interactions and optical photon generation and propagation. \geant\ version 11.1.2 and \rp{} version 3.4 are used for the studies presented in this section. The \eos{} detector is modeled in detail, including all PMTs, materials within the detector, as well as a comprehensive PMT response model and a simplified simulation of the \eos{} detector trigger.
The Directional Beta Source geometries are modeled in similar detail. This includes material properties, detailed internal structure including shielding material and the radioactive disk source, but not screws and PCBs. The scintillating fiber gate is simulated as a 0.2\,mm thick rectangular slab instead of several cylindrical fibers.
The visualizations of the modeled geometries are shown in Figure~\ref{fig:rat_geometry}. Further details on detector modeling and validation of the model in water are presented in \cite{EosWaterPerformance}.

In this section, MC simulations are used to study self-shadowing (Section~\ref{sec:shadowing}), expected collimation of exiting betas (Section~\ref{sec:collimation}) and characterization of background events from betas that do not exit the source (Section~\ref{sec:background}). Laboratory measurements were conducted to characterize the triggering efficiency of the self-triggering system, which are presented in Section~\ref{sec:triggering_efficiency}.

\subsection{Self-shadowing}\label{sec:shadowing}

\begin{figure}[t]
    \centering
    \includegraphics[width=0.32\textwidth]{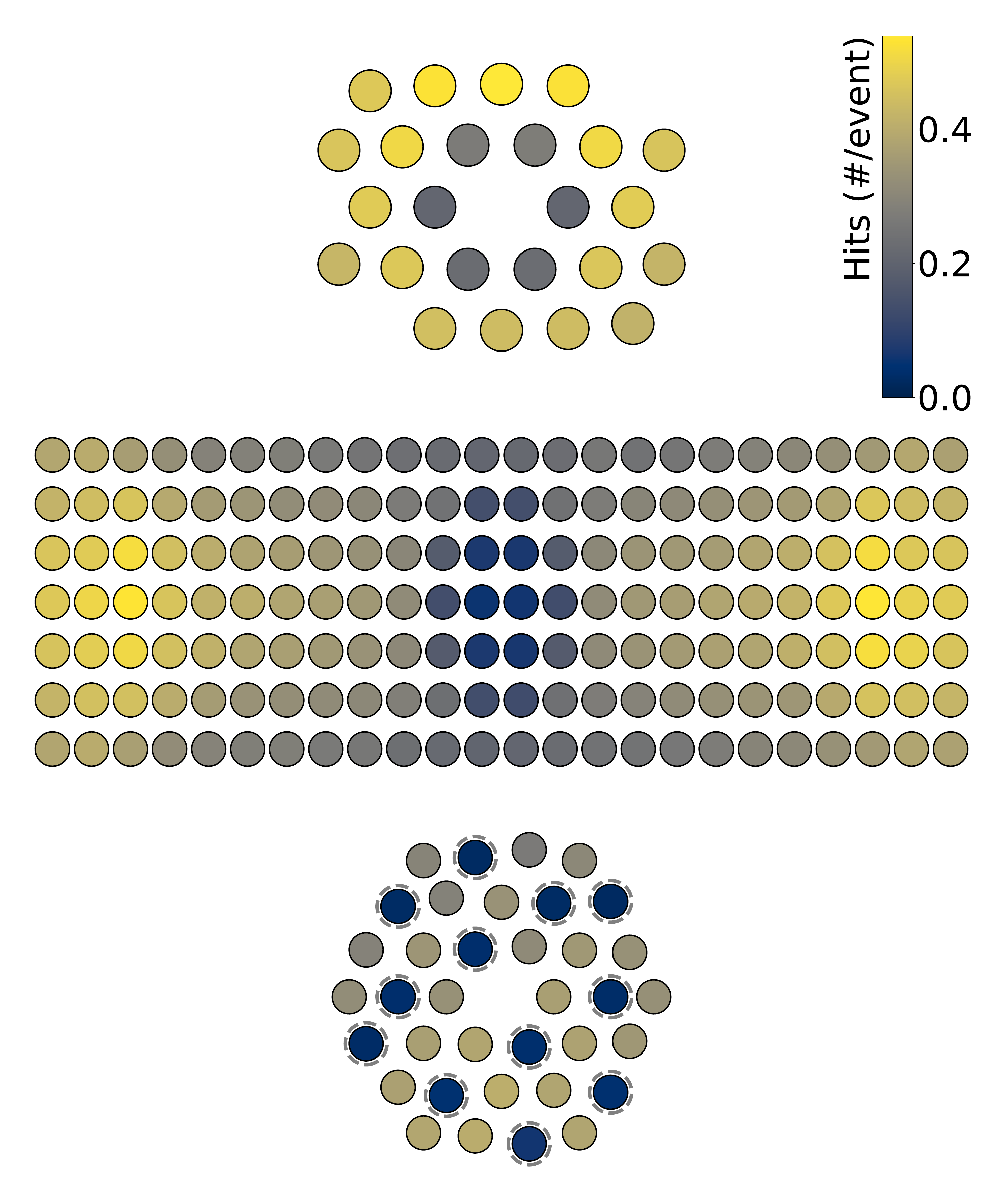}~
    \includegraphics[width=0.32\textwidth]{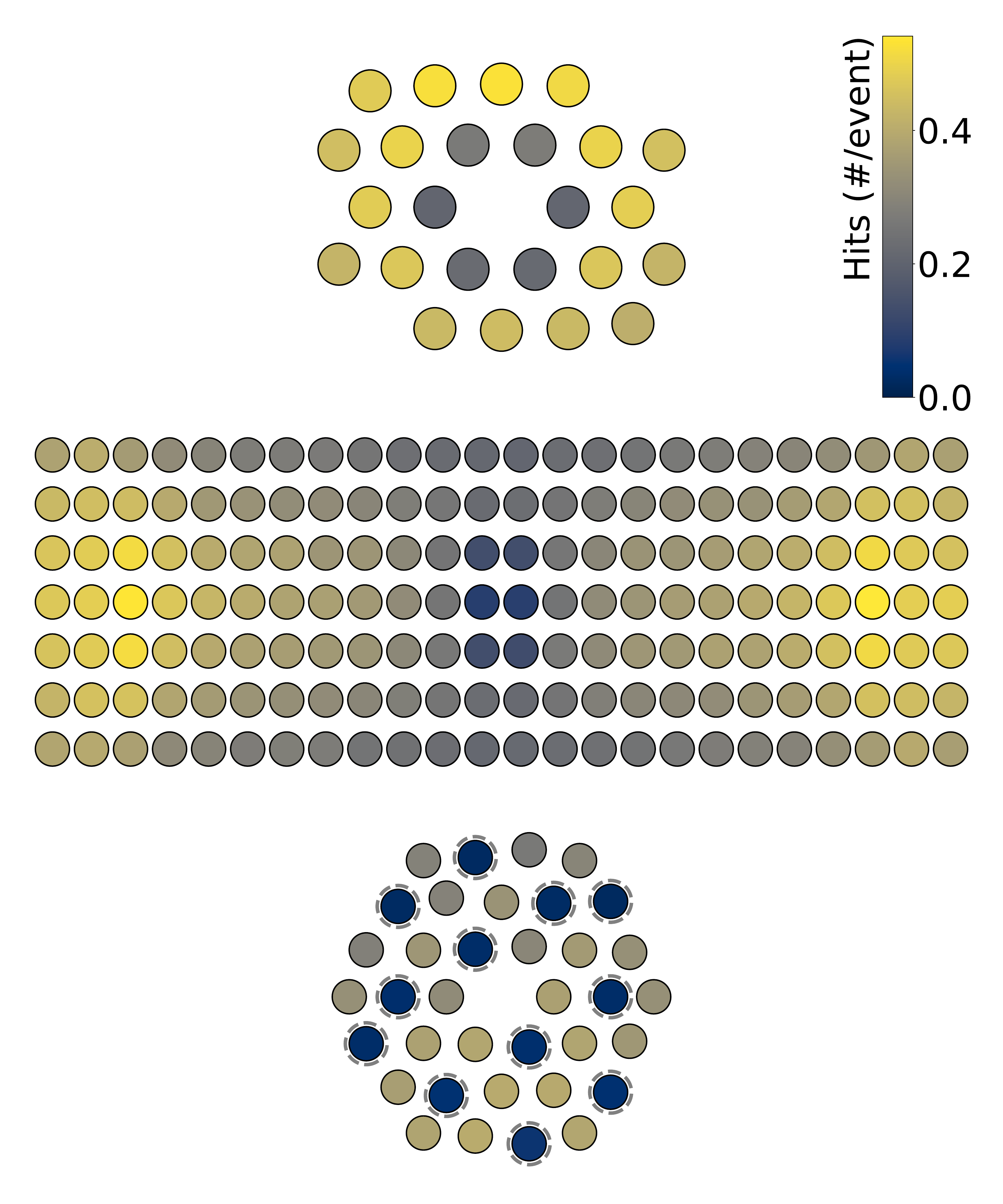}~
    \includegraphics[width=0.32\textwidth]{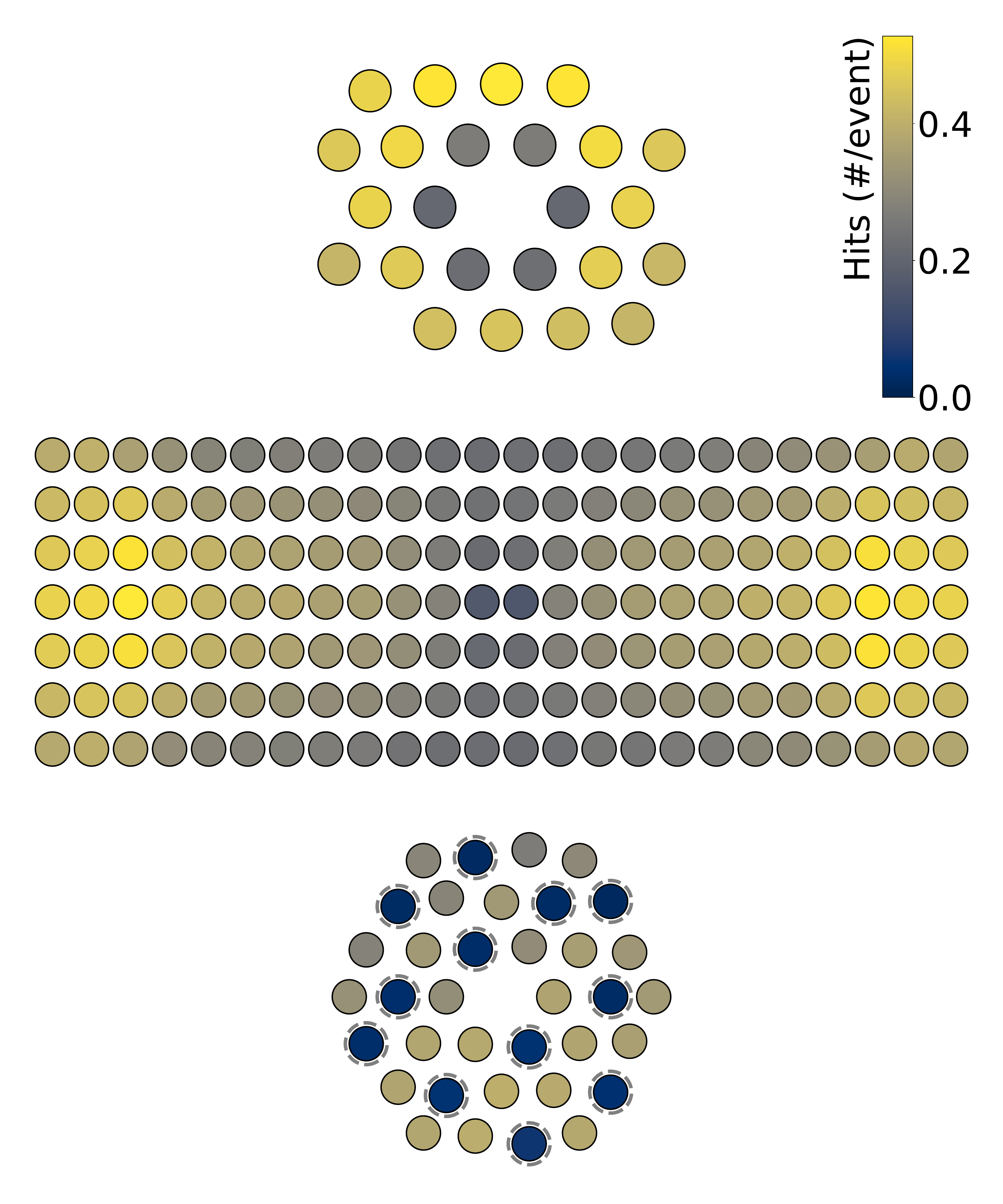}
    \caption{Event Display of MC simulations of the 30\,mm, 20\,mm and 12\,mm (from left to right) in the \eos{} detector filled with 1\% WbLS. The Directional Beta Sources are pointed sideways towards the viewer, and positioned at the center of the detector.}
    \label{fig:mc-shadow-study}
\end{figure}

To study the amount of shadowing expected from different source sizes and their impact on direction reconstruction, a simplified geometry of the Directional Beta Source, including only the overall shape of the source capsule, was used. The internal structure was omitted to focus on the effect of the shadow in isolation from other complications arising from the difference of internal structure between source sizes. The source geometry was placed at the center of the \eos{} detector, pointed sideways towards the barrel of the cylindrical detector. The inner vessel of the detector was filled with 1\% WbLS. 10,000 2\,MeV betas were simulated at the source tip with an initial momentum along the axis of the source, pointed away from the source. Event displays of these simulations are shown in Figure~\ref{fig:mc-shadow-study} for all three sizes, where the shadow of the larger source shows a notable visual difference. A simple figure of merit is used to quantify the amount of shadowing, where a ratio ($R$) is taken between the total amount of charge (across all events) seen by PMTs placed in front of the source and behind the source. The 30\,mm, 20\,mm and 12\,mm sources have $R =$ 1.70, 1.63, and 1.58 respectively, compared to an $R$ of 1.40 when there is no source geometry casting a shadow.

\subsection{Collimation of exiting betas}\label{sec:collimation}

\begin{figure}[t]
    \centering
    \includegraphics[width=.47\textwidth]{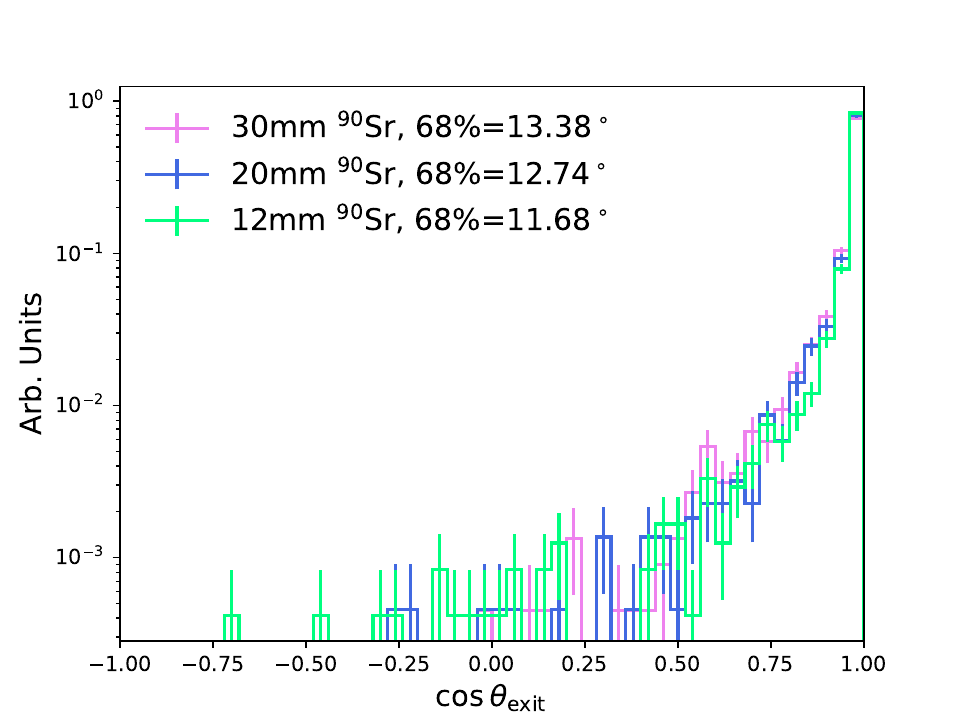}
    \includegraphics[width=.47\textwidth]{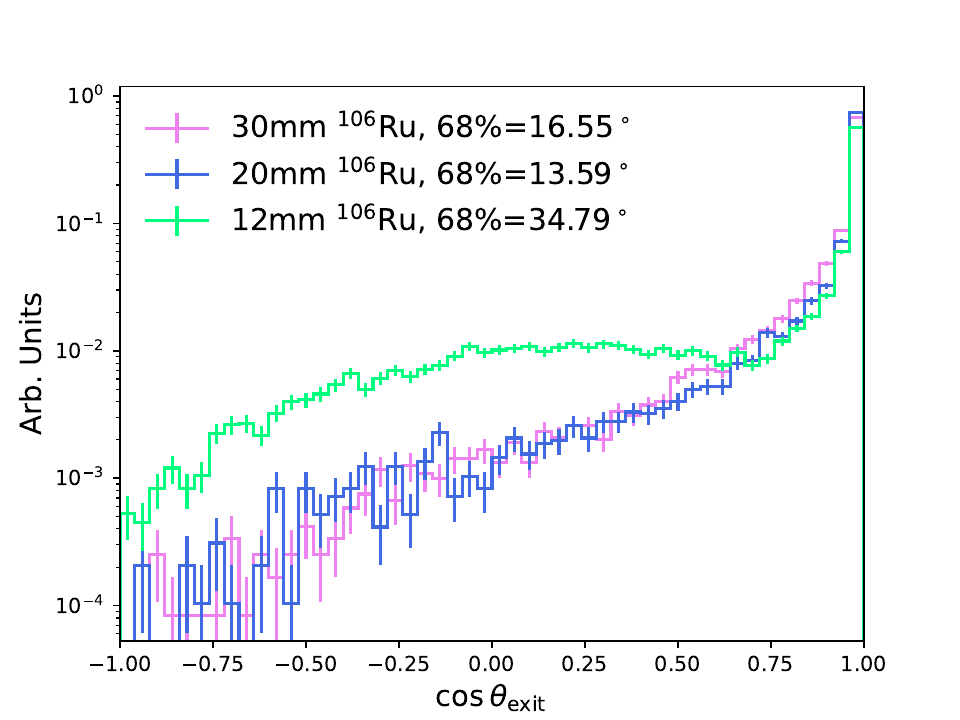}
    \includegraphics[width=.47\textwidth]{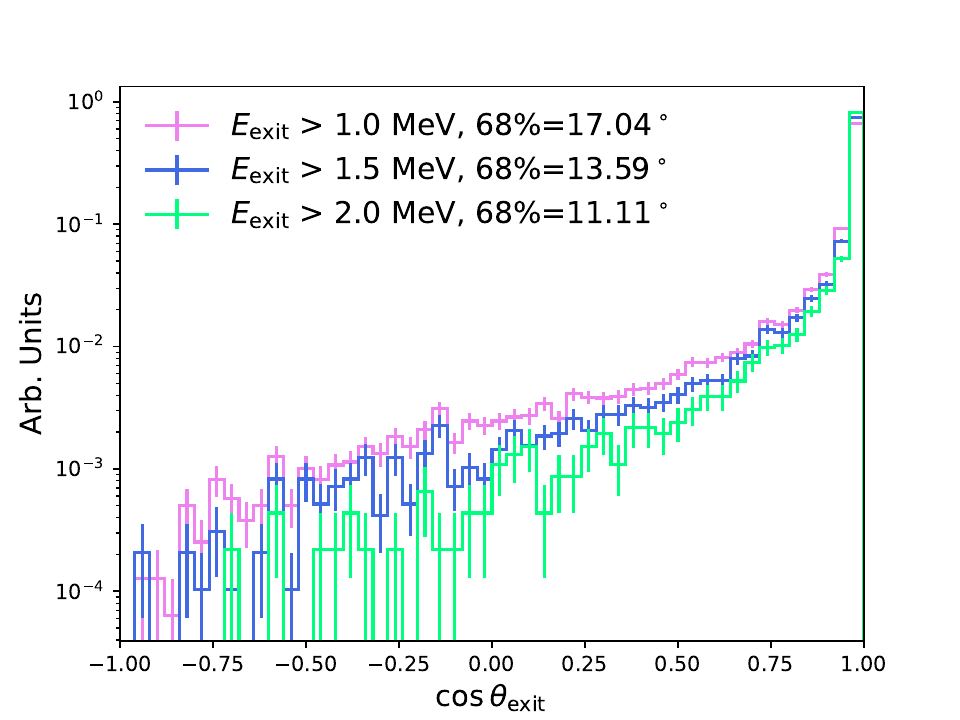}
    \caption{
    Comparison of the collimation of exiting beta particles. Plot labels indicate the 68th-percentile in degrees for each distribution.
    Top figures compare different sizes of (top left) \sr{} and (top right) \ru{} Directional Beta Sources. A selection of $E_{\mathrm{exit}} > 1.5\,\textrm{MeV}$ applied.
    Bottom figure shows the collimation of exiting beta particles from the 20\,mm \ru{} Directional Beta Source with different $E_{\mathrm{exit}}$ selections.
    }
    \label{fig:collimation_comparison}
\end{figure}

\begin{figure}[t]
    \centering
    \begin{minipage}[c]{0.4\textwidth}
        \centering
        \includegraphics[width=\textwidth]{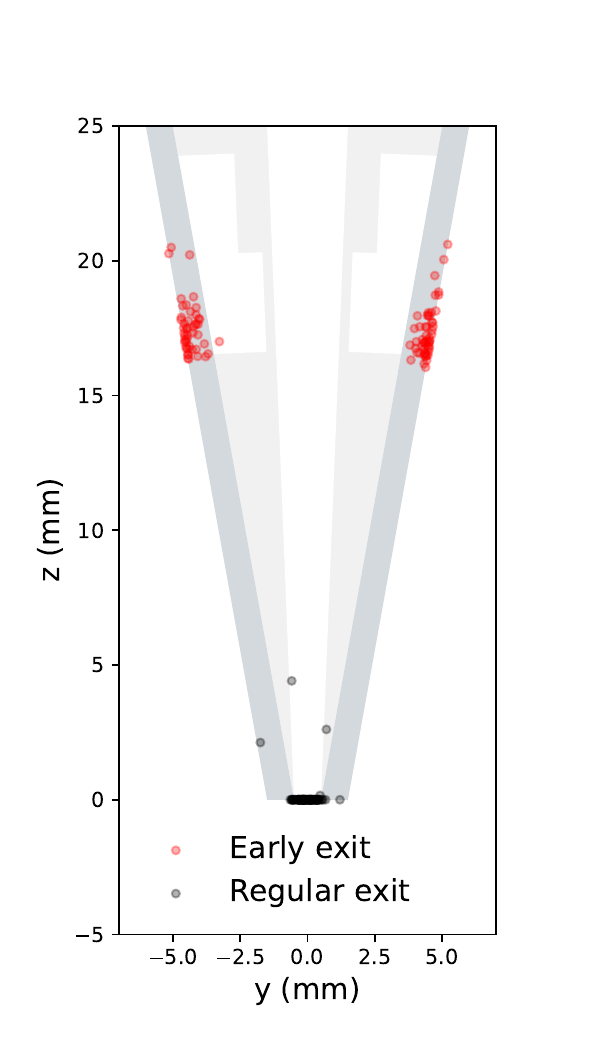}
    \end{minipage}
    \begin{minipage}[c]{0.47\textwidth}
        \centering
        \includegraphics[width=\textwidth]{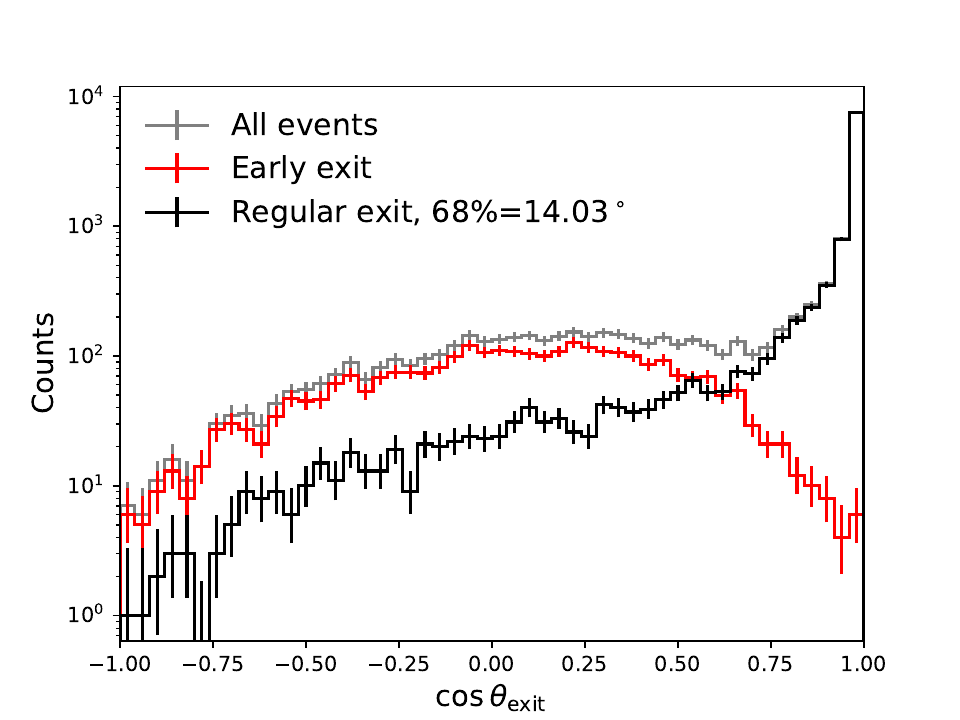}
    \end{minipage}
    \caption{The exiting position and $\cos\theta_{\mathrm{exit}}$ distribution of 100 events in the 12\,mm \ru{} source. ``Early exit'' events were selected by their exiting z positions, with respect to z = 10 mm. An ``early exit'' predominantly occurs where there are cavities in the metal shielding for the placement of SiPMs, and is the primary contributor of the secondary peak in the $\cos\theta_{\mathrm{exit}}$ distribution.}
    \label{fig:12mm_106Ru_study}
\end{figure}

To study the collimation of escaping betas, the beta decays of \y{} and \rh{} are simulated from within a fully modeled geometry of the Directional Beta Source. A thin disk-shaped volume with a diameter equal to the actual active area of the radioactive disk source is designated as the origin of the beta decays and is uniformly populated. The source is placed inside an empty volume and the truth information of the simulated tracks is saved. Out of 200 million events simulated, only events where the beta passes through the fiber gate volume (i.e., has the possibility of triggering) and exits the source capsule are considered. 
$\theta_{\mathrm{exit}}$ is defined as the angle between the axis along the source and the beta's momentum vector at the step that it exits the source capsule. The true exiting energy, $E_{\mathrm{exit}}$, is defined as the beta's true kinetic energy at this step.

The collimation of exiting betas for different source sizes and lower-energy cuts is presented in Figure~\ref{fig:collimation_comparison}. Results show that sources are expected to emit most of their betas at angles less than $20^\circ$ from the source axis for $E_{\mathrm{exit}} > 1.5$\,MeV, with improved collimation for higher-energy selections. A secondary peak exists for the 12\,mm \ru{} source due to higher energy betas that travel through the relatively thin metal shielding where the cavities for the SiPMs are located, and exit the source capsule through the side of the body rather than the tip. The exiting position and $\cos \theta_{\mathrm{exit}}$ distribution of these ``early exit'' events are presented in Figure~\ref{fig:12mm_106Ru_study}, where early exit events were selected by their exiting z positions. The $\cos \theta_{\mathrm{exit}}$ distributions show that these early exit events are the primary contributors to the secondary peak, and that the primary peak of the 12\,mm source is more collimated than the 30\,mm source and comparable to the 20\,mm source.

\subsection{Background events}\label{sec:background}

The MC sample described in Section~\ref{sec:collimation} is used to study the rate of background events from the Directional Beta Source. Events where the beta particle passes through the fiber gate volume are selected. These events are then separated into four categories:
\begin{itemize}
    \item The beta particle exits the source capsule cleanly ($P^{\mathrm{exit}}_{\mathrm{clean}}$).
    \item The beta particle exits the source capsule, but the energy deposited outside the source capsule (\Edep{}) is not solely from the beta, but contaminated by Bremsstrahlung or nuclear gammas ($P^{\mathrm{exit}}_{\mathrm{contam}}$). These events, while not considered background events, may contribute to the degradation of direction reconstruction performance.
    \item The beta particle \emph{fails} to exit the source capsule, and all energy is deposited within the source capsule (\Edep{} = 0). These events contribute to the false trigger rate of the Directional Beta Source, along with the false triggers caused by the dark rate of SiPMs. Higher false trigger rates lead to a higher possibility of accidental coincidences with a background event in the detector.
    \item The beta particle \emph{fails} to exit the source capsule, and some energy is deposited outside the source capsule (\Edep{} > 0), primarily in the form of nuclear gammas or Bremsstrahlung radiation. These events can imitate a real event by producing a coincidence trigger, but do not contain a beta signal.
\end{itemize}

\begin{table}[t]
    \centering
    \caption{Ratio of the number of events where the beta exits cleanly ($P^{\mathrm{exit}}_{\mathrm{clean}}$), exits with contamination ($P^{\mathrm{exit}}_{\mathrm{contam}}$), does not exit and no energy is deposited outside the source capsule ($P$(\Edep{} = 0)), or does not exit and some energy is deposited outside the source capsule ($P$(\Edep{} > 0)), out of all (200M) beta decays simulated. All selected events must also pass through the fiber gate volume. \label{tab:mc_rate}}
    \smallskip
    \renewcommand{\arraystretch}{1.15}
    \setlength{\tabcolsep}{8pt}
    \begin{tabular}{ccccc}
    \hline
    Source&$P^{\mathrm{exit}}_{\mathrm{clean}}$ (10$^{-4}$)&$P^{\mathrm{exit}}_{\mathrm{contam}}$ (10$^{-4}$)&$P$(\Edep{} = 0) (10$^{-4}$)&$P$(\Edep{} > 0) (10$^{-4}$)\\
    \hline
    \ru{} 30\,mm&1.295 $\pm$ 0.008&0.324 $\pm$ 0.004&11.204 $\pm$ 0.024&4.521 $\pm$ 0.015 \\
    \ru{} 20\,mm&0.995 $\pm$ 0.007&0.195 $\pm$ 0.003&14.292 $\pm$ 0.027&4.671 $\pm$ 0.015 \\
    \ru{} 12\,mm&2.330 $\pm$ 0.011&0.568 $\pm$ 0.005&88.560 $\pm$ 0.067&35.222 $\pm$ 0.042 \\
    \sr{} 30\,mm&1.117 $\pm$ 0.007&0.021 $\pm$ 0.001&16.038 $\pm$ 0.028&0.667 $\pm$ 0.006 \\
    \sr{} 20\,mm&0.950 $\pm$ 0.007&0.014 $\pm$ 0.001&21.049 $\pm$ 0.032&0.704 $\pm$ 0.006 \\ 
    \sr{} 12\,mm&1.729 $\pm$ 0.009&0.049 $\pm$ 0.002&154.847 $\pm$ 0.088&6.141 $\pm$ 0.018 \\
    \hline
    \end{tabular}
\end{table}

\begin{figure}[b]
    \centering
    \includegraphics[width=0.45\textwidth]{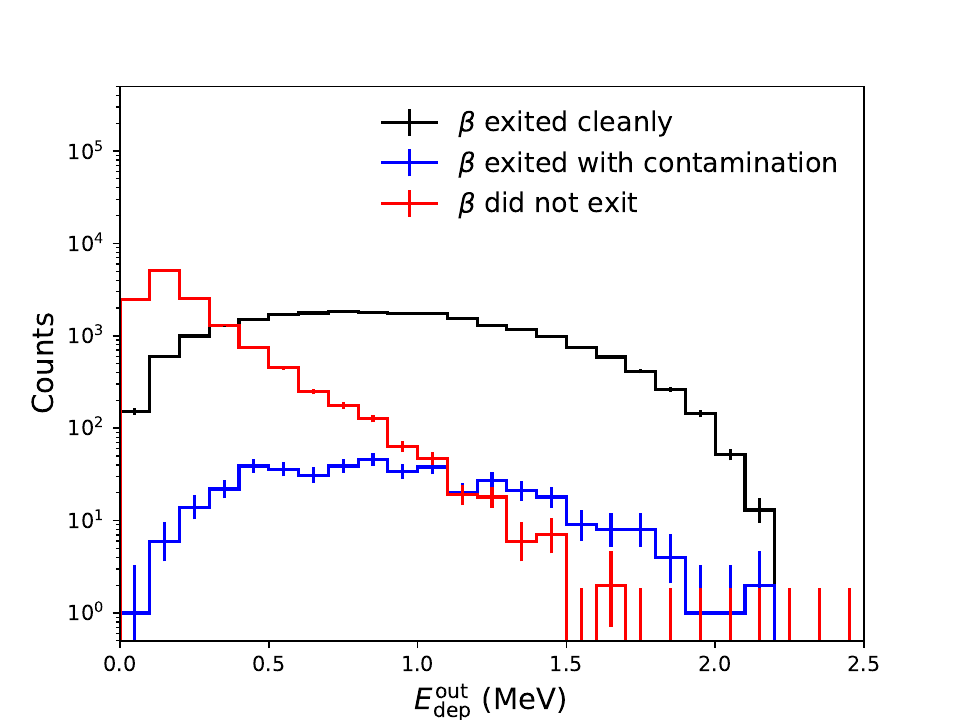}
    \includegraphics[width=0.45\textwidth]{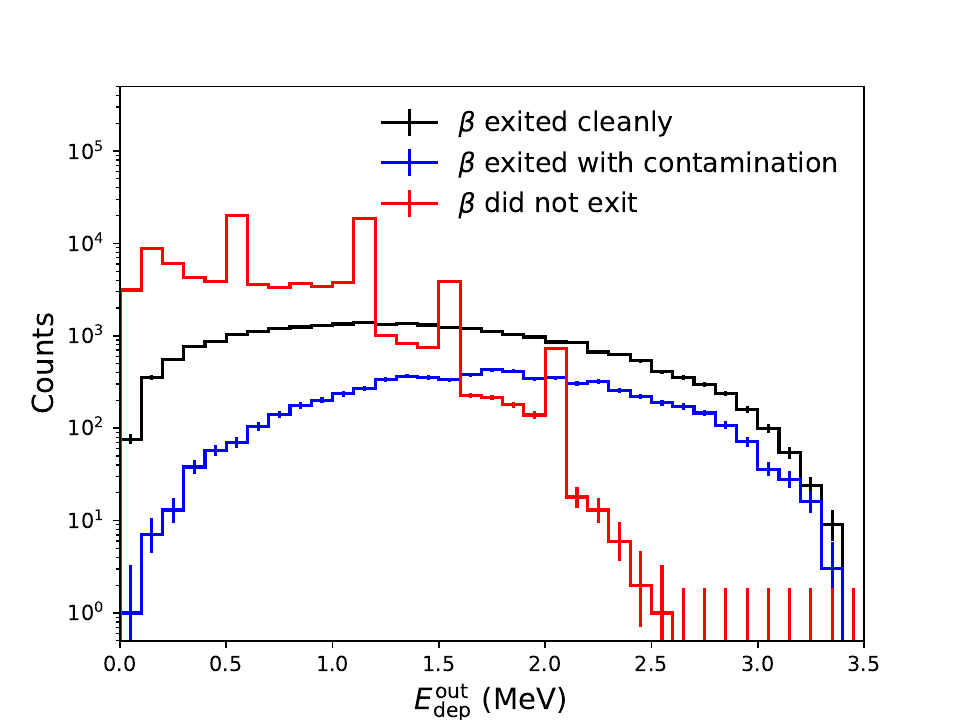}
    \caption{\Edep{} distribution of the 30\,mm \sr{} and \ru{} sources, for events where the beta exits cleanly with no contamination from Bremsstrahlung or nuclear gammas (black), beta exits with contamination (blue), and beta does not exit (red) the source capsule. The plot excludes events where \Edep{} = 0.}
    \label{fig:mc_bkg_Edist}
\end{figure}

Table~\ref{tab:mc_rate} shows the ratio of events (out of all simulated beta decays) that fall into the four categories explained above. The probability of background events for each source depends mainly on a few features of its design. Larger Directional Beta Sources have more shielding material the betas must traverse through, and the 20\,mm source has additional shielding power because of its tungsten shielding, reducing the amount of gammas that exit the source. The position of the self-triggering system with respect to the radioactive isotope differs for each source size. The ``fiber gate'' of the self-triggering system is placed at 19.5\,mm, 18\,mm, and 7.1\,mm away from the radioactive disk source for the 30\,mm, 20\,mm and 12\,mm sources respectively. The closer the fiber gate is to the radioactive disk source, the more likely it is for betas to create triggers but fail to exit the source.
Consequently, the 12\,mm source is expected to have the lowest signal-to-background ratio, as shown in Table~\ref{tab:mc_rate}. The signal-to-background ratio will additionally depend on a lower-energy cut, as the energy distribution of background events is lower than that of the exiting betas, as seen in Figure~\ref{fig:mc_bkg_Edist}. Selecting higher energy events can successfully reduce the amount of background events that originate from the source. For instance, a lower-energy cut of 1.0\,MeV and 2.1\,MeV will bring the background ratio for 30\,mm \sr{} and \ru{} sources down to about 1\%.

\subsection{Triggering efficiency of self-triggering system}\label{sec:triggering_efficiency}

\begin{figure}[b]
    \centering
    \includegraphics[width=.7\textwidth]{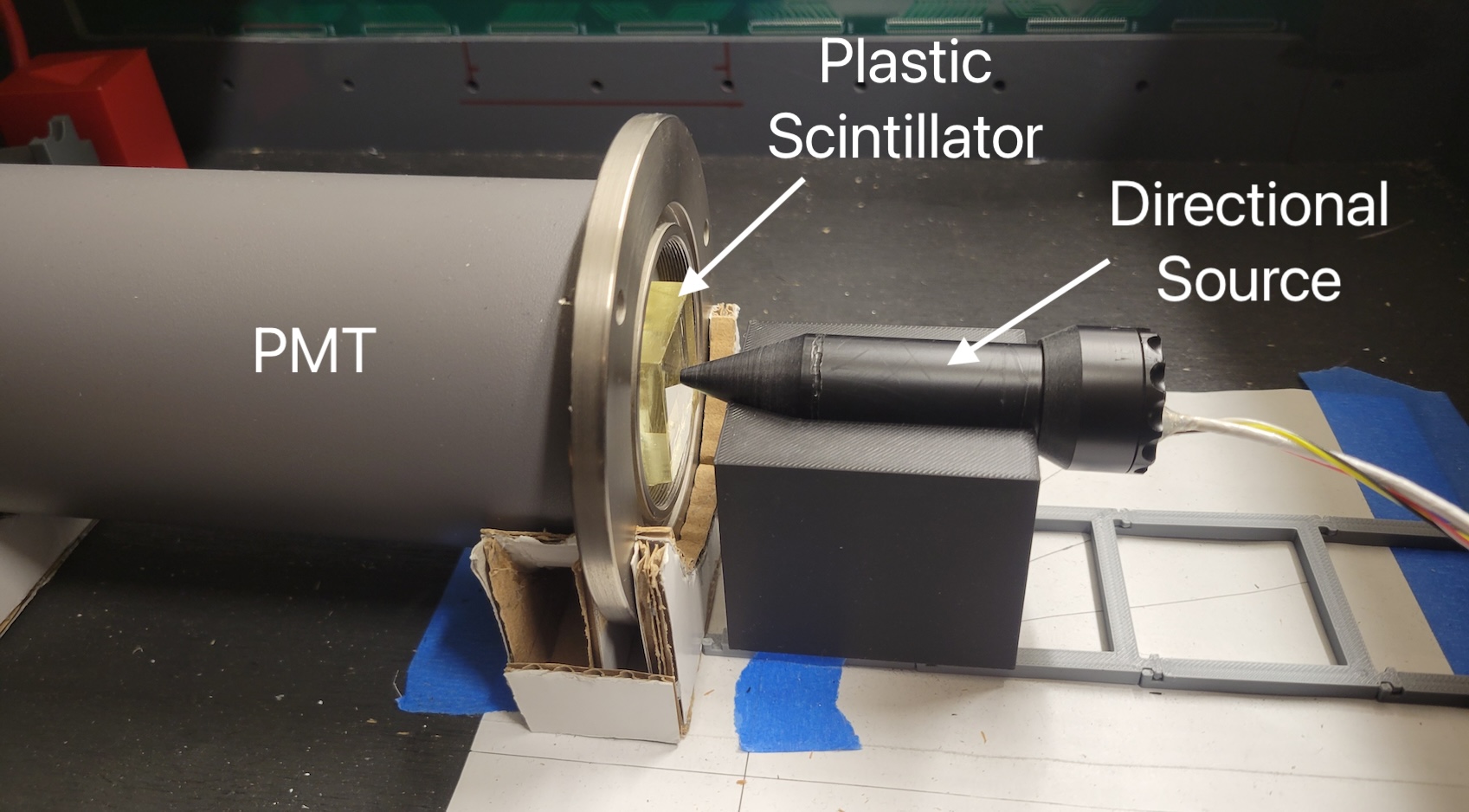}
    \caption{Laboratory measurement setup used to determine the conditional triggering efficiency and raw trigger rate of each Directional Beta Source.}
    \label{fig:benchtop_setup}
\end{figure}

The conditional triggering efficiency of the self-triggering system was evaluated through laboratory measurements. The experimental setup consisted of a dark box with an Electron Tubes 9266B 2-inch photomultiplier tube (PMT), operated at 1\,kV. A 3\,cm $\times$ 3\,cm $\times$ 1\,cm plastic scintillator block, repurposed from a muon-veto paddle whose formulation was not documented, was coupled to the PMT entrance window with EJ-550 silicone optical grease. The Directional Beta Source was placed in contact with the plastic scintillator block with its tip facing towards the PMT, as seen in Figure~\ref{fig:benchtop_setup}. The laboratory measurements were conducted at ambient temperatures between 18 and 24\,$^\circ$C. The PMT pulse and the trigger output from the self-triggering system were sent to a Tektronix MDO34 oscilloscope. The oscilloscope was connected to a computer, and the NI-VISA driver \cite{ni-visa} and \texttt{PyVISA} package \cite{pyvisa} enabled computer control and waveform readout.

A simple calibration of the PMT pulse heights to beta energy was performed by collecting data with \sr{} and \ru{} isotopes placed in front of the scintillating block and comparing the end point of the pulse height distribution to the expected beta energies. This calibration was done with the oscilloscope configured to trigger at 40\,mV on the PMT pulse, and resulted in a rough scale of 230\,mV per MeV.
For the laboratory measurement, the oscilloscope is configured to trigger at 100\,mV on the PMT pulse, which roughly corresponds to 0.43\,MeV betas.
On trigger, the digitized PMT pulses and Directional Beta Source trigger signals are saved to the computer. After collecting 10,000 events, an analysis script is used to look for a coincident Directional Beta Source trigger in each event. Of the saved events that triggered the PMT, the fraction that also produced a directional-beta-source trigger is defined as the \emph{conditional triggering efficiency}. This quantity applies to events accepted by the external scintillator and PMT threshold and is not an absolute efficiency for all emitted or escaping betas.

The process of saving digitized waveforms to the computer introduces non-negligible dead time, making the setup above insufficient for rate measurements. An alternate configuration is used to determine the \emph{raw trigger rate} of the Directional Beta Source. The oscilloscope is configured to trigger on the Directional Beta Source and keep count of the accumulated number of triggers. A Python script is used to start acquisition and read the total number of accumulated triggers after 3~minutes. This is repeated three times before and after a triggering efficiency measurement to monitor for any drifting in the bias voltage, and subsequently the trigger rate, caused by the voltage supplies powering the SiPMs.

\begin{figure}[b]
    \centering
    \includegraphics[width=.47\textwidth]{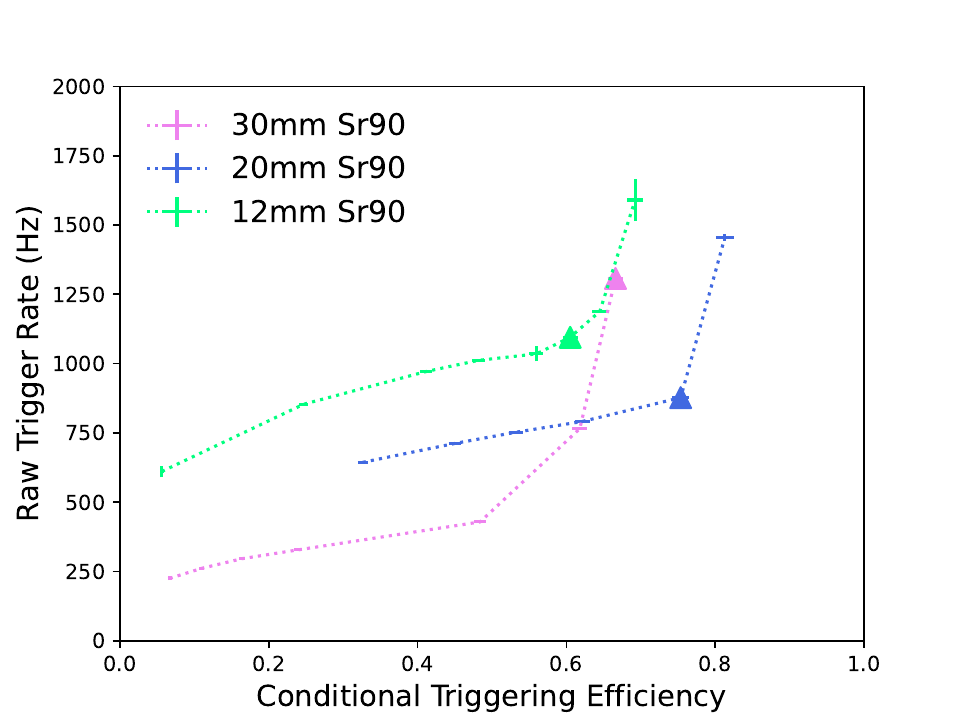}
    \includegraphics[width=.47\textwidth]{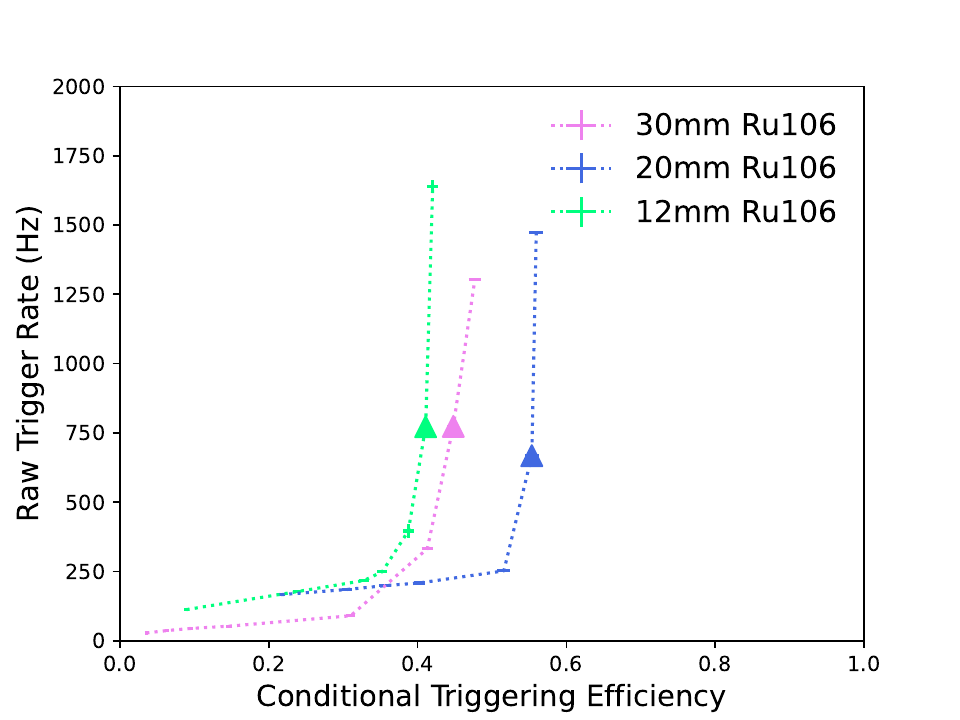}
    \includegraphics[width=.47\textwidth]{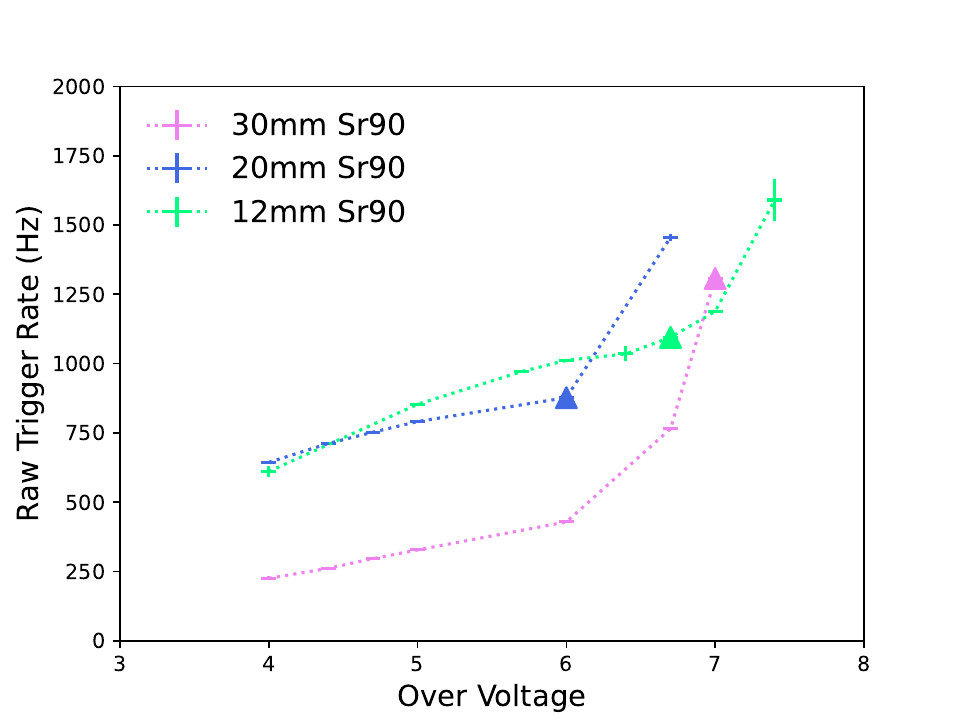}
    \includegraphics[width=.47\textwidth]{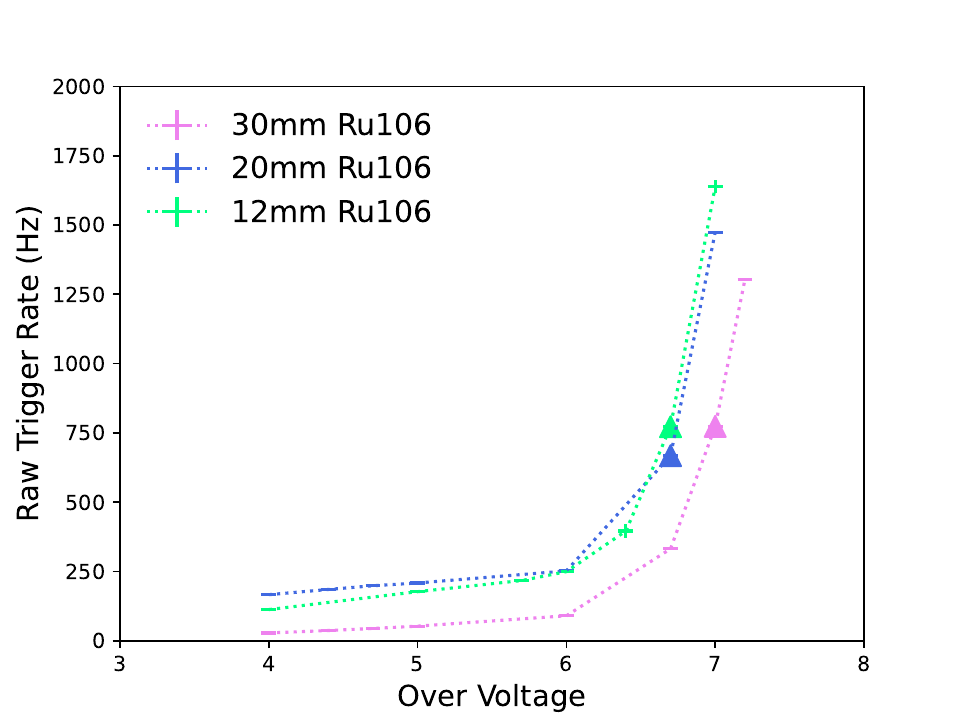}
    \caption{(Top) Raw trigger rate vs. conditional triggering efficiency for all constructed sources. (Bottom) Raw trigger rate vs. operating overvoltage on the SiPMs for all constructed sources. Triangle-shaped markers indicate the operating conditions used for deployment.}
    \label{fig:triggering_efficiency}
\end{figure}

The triggering efficiency is dependent on the configuration of the triggering electronics, such as the bias voltage delivered to the SiPMs, pulse amplification, and discrimination threshold of the SiPM pulses. Figure~\ref{fig:triggering_efficiency} shows the relation between the raw trigger rate and the triggering efficiency, measured at different operating overvoltages. The raw trigger rate includes triggers from betas exiting the source, false triggers from dark pulses on the SiPMs, and false triggers from betas that move through the self-triggering system but fail to exit the source. A rapid increase in raw trigger rate is seen when the discrimination threshold is low enough to discriminate on single photoelectron pulses from the SiPMs, most of which are dark pulses. For deployment in the detector, a bias voltage value is chosen to maximize the triggering efficiency while keeping the raw trigger rate at a reasonable level. These values are indicated in Figure~\ref{fig:triggering_efficiency} as triangle-shaped data points. These operating points correspond to raw trigger rates between 700\,Hz and 1\,kHz and triggering efficiencies ranging from 40\% to 80\%, depending on the source.

While all six sources show similar overall behavior, we expect their raw trigger rates and triggering efficiencies to vary for several reasons.
The higher raw trigger rate of the \sr{} sources compared to the \ru{} sources is likely due to the $\beta^-$ decay of \sr{} to \y{}. The decay energy of this process is 545.9\,keV, while the decay energy of \ru{} to \rh{} is 39.4\,keV, making the former much more likely to create a detectable signal in the self-triggering system.
The higher triggering efficiencies of the 20\,mm sources may be explained by the length of the fiber gates. The 20\,mm sources house the shortest fiber gates at approximately 3\,mm, while the fiber gates in the 30\,mm and 12\,mm sources are approximately 4\,mm long. Shorter fiber gates carry more light to the SiPMs, leading to larger SiPM pulses and higher triggering efficiency.
The self-triggering system of the 12\,mm source is placed closest to the radioactive isotope, increasing the false trigger rate from betas that trigger but fail to exit the source. This effect is strong enough to overpower the fact that the 12\,mm source holds a radioactive disk source with a nominal activity that is one-fifth of the 20\,mm and 30\,mm sources.
Finally, it should be noted that the radioactive isotopes may have varying activities, as the isotopes were purchased at different times and the actual activity can deviate from the quoted value.

\section{Deployment in \eos{}}\label{sec:deployment}

\eos{} has collected data with the inner vessel filled with water, WbLS and linear alkylbenzene (LAB) with 2,5-diphenyloxazole (PPO) at various time periods since May 2024. The performance of the \eos{} detector filled with water, along with more details on data collection method and analysis strategies, is presented in \cite{EosWaterPerformance}. In this section, we demonstrate the successful deployment of the Directional Beta Sources in the \eos{} detector filled with water and 1\% WbLS.

\paragraph{Trigger configuration.}
A dedicated trigger configuration is used for the Directional Beta Source. All 239 PMTs in the \eos{} detector are powered and read out by custom high voltage boards (HVSSs) that produce a square trigger pulse for each PMT pulse that crosses a programmable threshold. The square pulses are summed at a central analog summing board (CASB) to create an analog sum, which in turn emits a trigger when the analog sum crosses the global trigger threshold, producing a `detector trigger'. The detector trigger and the Directional Beta Source trigger are both sent to the central trigger board (CTB). The CTB looks for a coincidence between the two trigger signals in a 128\,ns bidirectional window before emitting a final `global trigger'. At global trigger, the digitized waveforms of all \eos{} PMTs are collected and saved to a disk. The Directional Beta Source trigger signal is also digitized and saved to the disk at this step.

\begin{figure}[t]
    \centering
    \includegraphics[width=.6\textwidth]{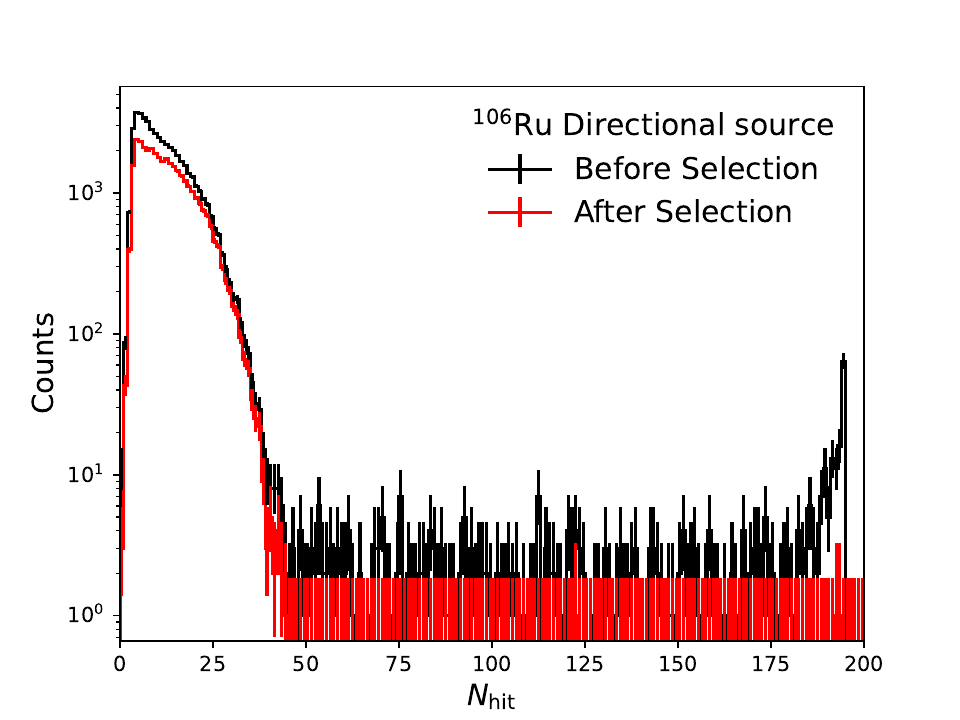}
    \caption{\nhit{} distribution for a 20\,mm \ru{} Directional Beta Source in the \eos{} detector, before and after applying the $\Delta t$ selection cuts described above, but not \np{} cuts. Uncertainties are statistical only.}
    \label{fig:nhit_selection}
\end{figure}

\paragraph{Event selection.}
A stricter coincidence between the two triggers is enforced during data processing to further eliminate background events. A truncated average PMT time-residual, $\langle t^{\mathrm{source}}_{\mathrm{res}}\rangle$, is found for each triggered event. $t^{\mathrm{source}}_{\mathrm{res}}$ is defined as
\begin{equation}
    t^{\mathrm{source}}_{\mathrm{res}} = t_{\rm{PMT}} - t_{\rm{tof}},
\end{equation}
where $t_{\rm{PMT}}$ is the PMT pulse arrival time with respect to the global trigger, determined by fitting a lognormal function to the PMT pulse and $t_{\rm{tof}}$ is the photon time-of-flight from the known position of the tip of the source to the PMT. $\langle t^{\mathrm{source}}_{\mathrm{res}}\rangle$ is defined as the mean of the hits between the 25\% and 75\% quantile of the time-residuals $t^{\mathrm{source}}_{\mathrm{res},i}$ of a given event $i$. Using only the inner 50\% reduces the possible bias caused by PMT dark pulses.
The Directional Beta Source trigger time is determined by finding the time the 5\,V CMOS signal crosses a threshold of 1\,V. The time difference, $\Delta t$, is calculated between the Directional Beta Source trigger time and $\langle t^{\mathrm{source}}_{\mathrm{res}}\rangle$. A Gaussian distribution is fit to $\Delta t$ values for a dataset at a given source position and direction, and events with $\Delta t$ that fall within $\pm2\sigma$ of the Gaussian fit are accepted. The $\sigma$ value ranges from 0.82\,ns to 1.54\,ns depending on the position and pointed direction of the Directional Beta Source. The \nhit{} distribution before and after this selection is shown in Figure~\ref{fig:nhit_selection}.

All figures and data shown in this section also include an additional selection based on either prompt \nhit{} (\np{}) in water, or total charge (\qtot{}) in WbLS. \np{} is defined as the number of hit PMTs selected with $-2\,\mathrm{ns} < t^{\mathrm{peak}}_{\mathrm{res}} < 4\,\mathrm{ns}$, where $t^{\mathrm{peak}}_{\mathrm{res}}$ is the peak of the time-residual distribution. A cut of 12 $\leq$ \np{} $\leq$ 40 ensures that we exclude low-energy events with higher background ratios and poorer collimation, avoid triggering artifacts near the trigger threshold, and veto high-energy background events that are beyond the Q-value of the source isotope. A selection of \qtot{} $\geq$ 30\,pC is used instead for WbLS since \np{} fails to capture the energy information from the slower scintillation photons.

\begin{figure}[t]
    \centering
    \includegraphics[width=.4\textwidth]{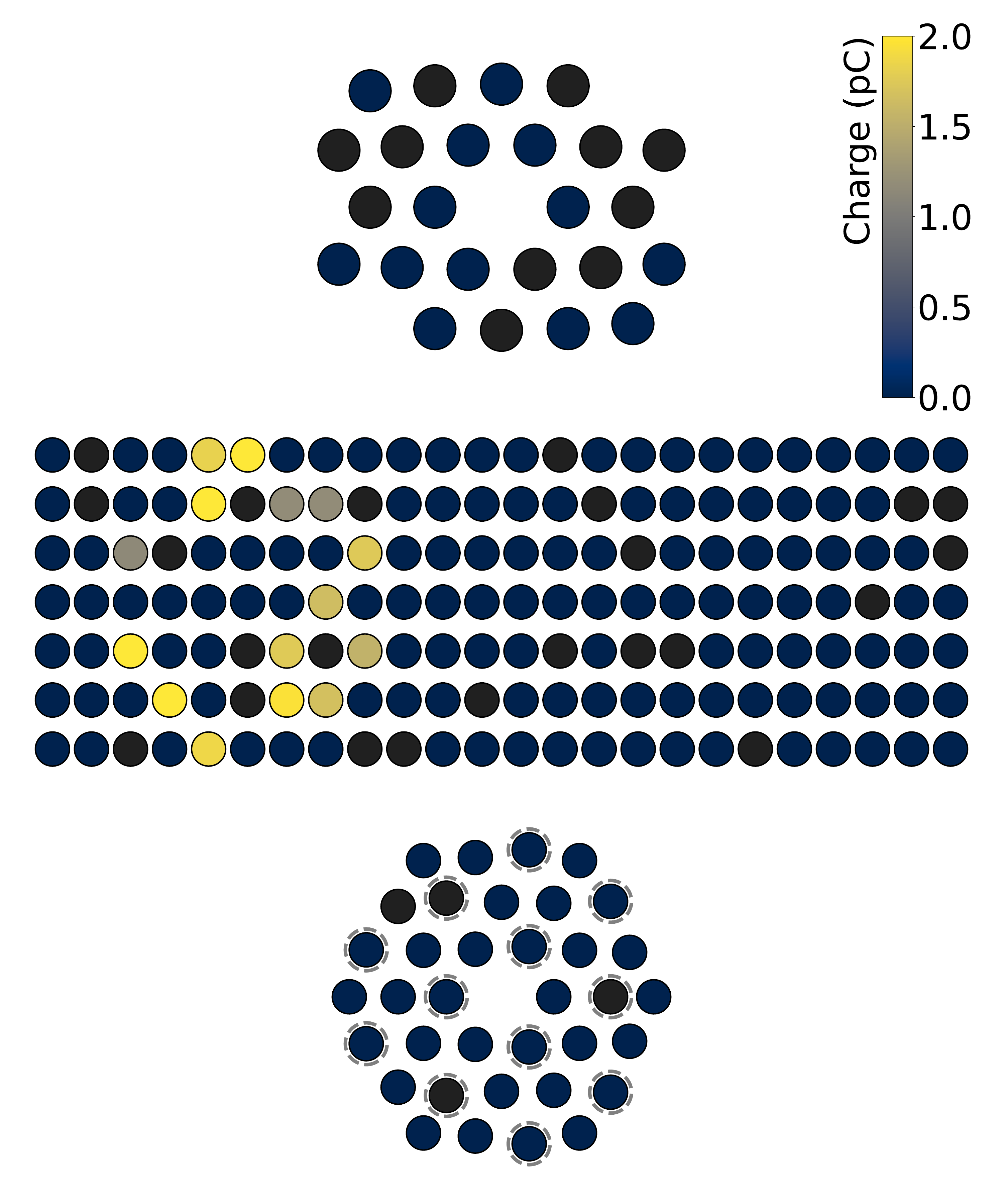}
    \qquad
    \includegraphics[width=.4\textwidth]{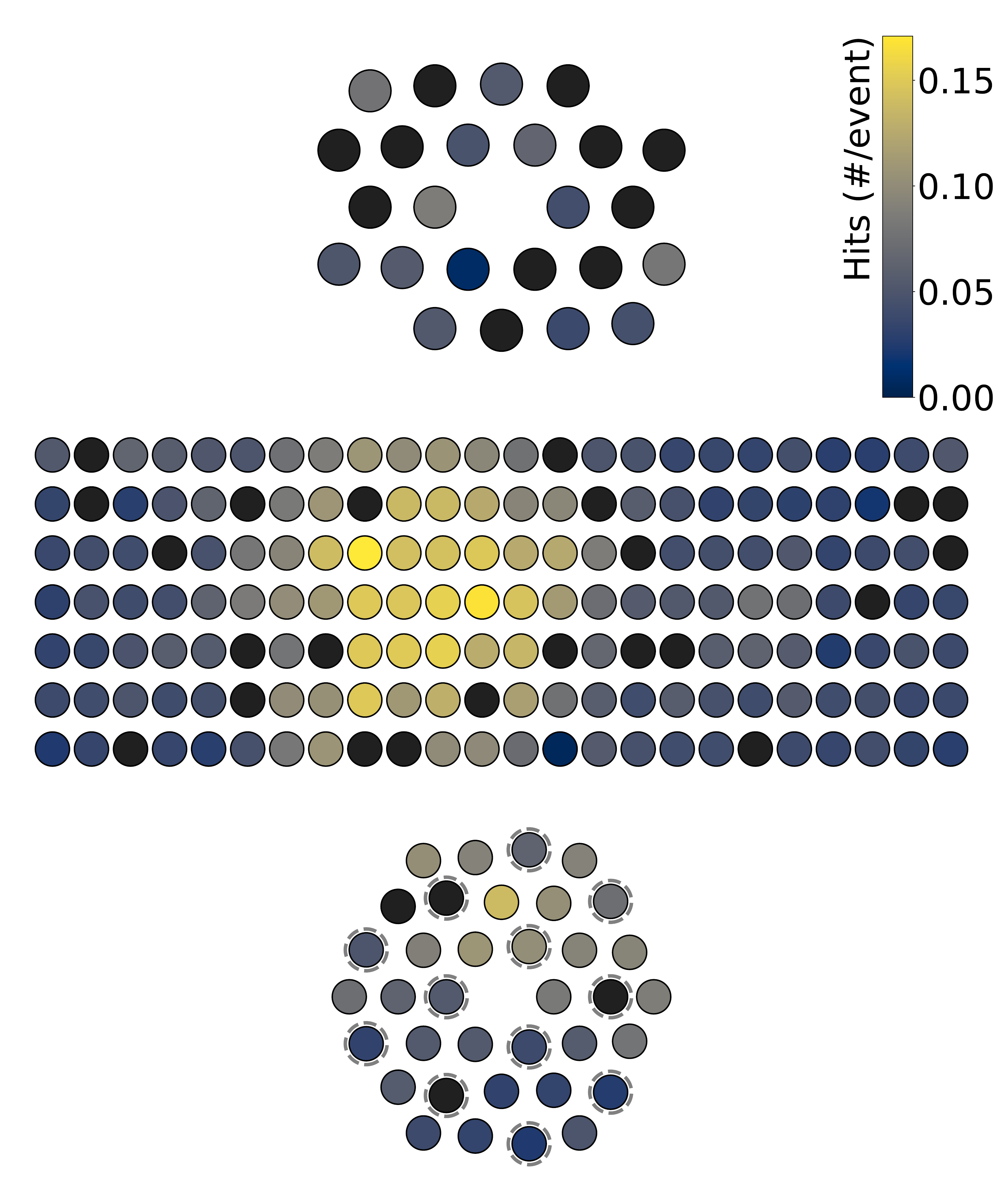}
    \caption{Event displays of a 30\,mm \sr{} Directional Beta Source positioned at the center of the \eos{} detector, pointed sideways. (Left) Cherenkov ring from a single tagged beta event. The color scale indicates charge of prompt hits, capped at 2\,pC. (Right) Display of tagged beta events from a single data taking run ($N_{events}$ = 4711). The color scale indicates number of prompt hits on a given PMT, normalized by the total number of events.}
    \label{fig:water_event_display}
\end{figure}

\paragraph{Deployment.}
Two 30\,mm Directional Beta Sources were completed in May 2024 and have been tested and deployed in the \eos{} detector since June 2024. The 20\,mm and 12\,mm sources were subsequently completed and started being deployed in mid and late 2025. Sources were deployed at z positions from -50\,cm to +50\,cm in 10\,cm steps with respect to the center of the detector with the source pointing straight down. Selected source sizes were also deployed at fewer positions with the source pointed 45$^\circ$ from the downward vertical and sideways (90$^\circ$). Figure~\ref{fig:water_event_display} (left) shows the event display containing a visible Cherenkov ring from a single beta event of the \sr{} 30\,mm source in water, directed sideways towards the barrel PMTs of the detector. The right panel displays all events from a single data taking run, clearly demonstrating the collimation of beta events from the source. 

During deployment, the 30\,mm \sr{} source experienced two water leaks: one after mishandling prevented the POM shell from closing correctly following an inspection, and a second caused by a crack in the POM shell. After both incidents, the components were cleaned of residual moisture and corrosion, the electronics were replaced, and the source was reassembled. The source operated as expected thereafter.

\paragraph{Background rate estimation.}
Background events come from accidental coincidences between a false trigger in the Directional Beta Source and a background event in the \eos{} detector.
The background rate is estimated by assuming a flat background in the $\Delta{t}$ distribution. A pedestal is calculated by integrating the number of events in the $\Delta{t}$ distribution between 15\,ns and 55\,ns from both edges of the selection range after applying the \np{} selection. This pedestal is then used to estimate the number of background events within the range of the $\Delta{t}$ selection.
For the runs used to estimate backgrounds, the Directional Beta Sources are at varying positions, rotations, and run times. The mean rates, run-to-run standard deviations, and background percentages for data taken in water and WbLS 1\% are reported in Table~\ref{tab:rates} and Table~\ref{tab:rateswbls}, respectively. Reported rates are averaged for all data taking runs for the given source. The \sr{} 12\,mm source is the only source that was not deployed during the water phase.
The background rates are comparable to the run-to-run variation in total event rate, and the background percentage is on the percent level for the \sr{} 12\,mm source and on sub-percent level for all other sources.
Across the water and WbLS data sets, the relative counting-statistical uncertainties are below 1\% for the event rates and at most 6.1\% for the background rates. These uncertainties are not included in the tables because the run-to-run standard deviations provide the more relevant measure of variation among source positions and orientations.

\begin{table}[t]
\centering
\caption{Event and background rates estimated using Directional Beta Source data taken with the \eos{} inner vessel filled with water.
For each source, the table reports the unweighted mean and sample standard deviation (SD) of the rates measured in the individual data-taking runs. The \sr{} 12\,mm source was not deployed during this phase and is therefore not included.
\label{tab:rates}}
\smallskip

\renewcommand{\arraystretch}{1.15}
\setlength{\tabcolsep}{15pt}
\begin{tabular}{c c c c c c}
\hline
Source
& \multicolumn{2}{c}{Event rate (Hz)}
& \multicolumn{2}{c}{Background rate (Hz)}
& Background \\
\cline{2-3}\cline{4-5}
& Mean & Run SD & Mean & Run SD & fraction \\
\hline
\ru{} 30\,mm & 1.08  & 0.14  & 0.00142 & 0.00013 & 0.13\% \\
\sr{} 30\,mm & 0.412 & 0.061 & 0.00233 & 0.00066 & 0.57\% \\
\ru{} 20\,mm & 1.78  & 0.15  & 0.00137 & 0.00031 & 0.08\% \\
\sr{} 20\,mm & 1.37  & 0.57  & 0.00417 & 0.00053 & 0.30\% \\
\ru{} 12\,mm & 0.576 & 0.039 & 0.00066 & 0.00015 & 0.11\% \\
\hline
\end{tabular}
\end{table}

\begin{table}[t]
\centering
\caption{Event and background rates estimated using Directional Beta
Source data taken with the \eos{} inner vessel filled with 1\% WbLS.
For each source, the table reports the unweighted mean and sample
standard deviation (SD) of the rates measured in the individual
data-taking runs.
\label{tab:rateswbls}}
\smallskip
\renewcommand{\arraystretch}{1.15}
\setlength{\tabcolsep}{15pt}
\begin{tabular}{c c c c c c}
\hline
Source
& \multicolumn{2}{c}{Event rate (Hz)}
& \multicolumn{2}{c}{Background rate (Hz)}
& Background\\
\cline{2-3}\cline{4-5}
& Mean & Run SD & Mean & Run SD & fraction\\
\hline
\ru{} 30\,mm & 13.6  & 1.2   & 0.037   & 0.034   & 0.27\% \\
\sr{} 30\,mm & 6.24  & 0.22  & 0.0336  & 0.0024  & 0.54\% \\
\ru{} 20\,mm & 19.8  & 2.1   & 0.0243  & 0.0026  & 0.12\% \\
\sr{} 20\,mm & 21.3  & 0.83  & 0.0748  & 0.0099  & 0.35\% \\
\ru{} 12\,mm & 28.40 & 0.75  & 0.02355 & 0.00022 & 0.08\% \\
\sr{} 12\,mm & 6.569 & 0.081 & 0.0786  & 0.0010  & 1.20\% \\
\hline
\end{tabular}
\end{table}

\section{Discussion}

Designing and constructing three source sizes was motivated by the self-shadowing effect and the availability of radioactive disk sources at the time. The construction of successive Directional Beta Sources also provided opportunities to refine the design. In deployment, the sources reliably delivered the targeted event rates with low accidental-background fractions. Changes between iterations therefore focused primarily on reducing electronic noise, simplifying assembly, and mitigating identified mechanical issues rather than altering the overall design concept.

Future iterations of the source may benefit from having a single common source design and incorporating attachments on the POM shell to add volume, rather than having three separate source designs for each size. This will eliminate the difference in internal structure between the source sizes, but still allow data collection with varying amounts of shadowing for studies in hybrid detectors. If radioactive disk sources and SiPMs with smaller form factors are available, it may be possible to further reduce the overall size while optimizing the performance of the source. Replacing the fiber gate with a thin sheet of plastic scintillator may improve the triggering efficiency.

\section{Conclusion}

We have developed and deployed six compact, self-triggering Directional Beta Sources for calibration studies in the \eos{} hybrid optical detector. Each source combines a sealed \sr{} or \ru{} disk source, passive shielding and collimation, and a scintillating-fiber coincidence tag in a serviceable, water-tight housing. The six sources span three body diameters and provide different combinations of source shadowing, shielding, activity, and internal geometry.

The available benchtop measurements establish conditional fiber-trigger efficiencies of 40--80\% at the selected operating points. \geant-based simulations characterize the angular and energy distributions of escaping betas and identify source-associated event categories, including betas that cross the fiber gate but remain contained and secondary radiation that deposits energy outside the housing. The simulations also show that source shadowing can introduce an apparatus-induced directional asymmetry that must be included when the sources are used to validate electron-direction reconstruction.

Deployments at multiple positions and orientations in \eos{} demonstrate acquisition of tagged beta samples in both water and 1\% WbLS. Following timing and detector-response selections, the measured signal rates are approximately 0.4--1.8\,Hz in water and 6--28\,Hz in 1\% WbLS, with estimated accidental-background fractions no greater than 1.2\% for the configurations reported here. The presented results therefore establish the Directional Beta Sources as an instrumentation platform that provides event samples with known source positions and mechanical orientations and with configuration-dependent angular and energy distributions. These samples can be used with explicit modeling of each housing and its optical shadow to test detector-response simulations and directional-reconstruction methods.

\acknowledgments
Work conducted at Lawrence Berkeley National Laboratory was performed under the auspices of the U.S. Department of Energy under Contract DE-AC02-05CH11231. The work conducted at Lawrence Livermore National Laboratory was supported by the U.S. Department of Energy under contract DE-AC52-07NA27344, release number LLNL-JRNL-2027171. The work conducted at Brookhaven National Laboratory was supported by the U.S. Department of Energy under contract DE-AC02-98CH10886. The work conducted at Oak Ridge National Laboratory was supported by the U.S. Department of Energy under contract number DE-AC05-00OR22725. The work conducted at Oxford was supported by the Royal Society. The project was funded by the U.S. Department of Energy, National Nuclear Security Administration, Office of Defense Nuclear Nonproliferation Research and Development (DNN R\&D). This material is based upon work supported by the U.S. Department of Energy, Office of Science, Office of High Energy Physics, under Award Number DE-SC0018974. This work is supported as part of the Growth in Research Opportunities With Traineeship in High energy physics at Minority Serving Institutions (GROWTH-MSI) program funded by the DOE Office of Sciences High Energy and Nuclear Physics, Grant number DE-SC0023725. This research used the Savio computational cluster resource provided by the Berkeley Research Computing program at the University of California, Berkeley (supported by the UC Berkeley Chancellor, Vice Chancellor for Research, and Chief Information Officer).
We would like to thank the Scientific Instrument Facility at Boston University for their work on the construction of the Directional Beta Sources.

\bibliographystyle{JHEP}
\bibliography{biblio.bib}

\end{document}

%% file: authorlist.tex
\author[a,b]{S.~Arora,}
\author[a,b]{M.~Askins,}
\author[c]{A.~J.~Bacon,}
\author[a,b]{Z.~Bagdasarian,}
\author[d,e]{A.~Baldoni,}
\author[f]{L.~Bartoszek,}
\author[g]{M.~Bergevin,}
\author[a,b]{Y.~Bezawada,}
\author[h]{E.~Blucher,}
\author[f]{J.~Boissevain,}
\author[b]{R.~Bonventre,}
\author[a,b]{E.~J.~Callaghan,}
\author[d]{D.~F.~Cowen,}
\author[i]{M.~Diwan,}
\author[c]{M.~Dubnowski,}
\author[a,b]{P.~Englezos,}
\author[a,b]{S.~Gadamsetty,}
\author[j]{C.~Grant,}
\author[c]{B.~Harris,}
\author[a,b]{M.~R.~Hebert,}
\author[j,1]{S.~Jeon,}
\author[a,b]{T.~Kaptanoglu,}
\author[j]{A.~Katt,}
\author[c]{J.~R.~Klein,}
\author[c]{T.~Kroupov\'a,}
\author[a,b]{L.~Lebanowski,}
\author[k]{A.~Mastbaum,}
\author[c]{C.~Mauger,}
\author[c]{G.~Mayers,}
\author[l]{M.~Miller,}
\author[l]{J.~Nachtman,}
\author[a,b,c]{S.~Naugle,}
\author[m]{J.~Newby,}
\author[c]{M.~Newcomer,}
\author[c]{A.~Nikolica,}
\author[a,b]{G.~D.~Orebi~Gann,}
\author[n]{A.~Phipps,}
\author[a,b]{L.~Pickard,}
\author[c]{R.~C.~Pitelka,}
\author[o]{L.~Ren,}
\author[a,b]{A.~Rincon,}
\author[i]{R.~Rosero,}
\author[a,b]{N.~Rowe,}
\author[a,b]{H.~J.~Ryoo,}
\author[j]{J.~Ryshkewitch,}
\author[b]{J.~Saba,}
\author[p]{S.~Schoppmann,}
\author[c]{J.~Shen,}
\author[a,b]{M.~Smiley,}
\author[a,b,j]{H.~Song,}
\author[p,q]{H.~Steiger,}
\author[r]{B.~Tam,}
\author[l,s]{E.~Tiras,}
\author[t]{W.~H.~To,}
\author[u]{M.~R.~Vagins,}
\author[c,f]{R.~Van~Berg,}
\author[b]{J.~Wallig,}
\author[d]{G.~Wendel,}
\author[v]{M.~Wetstein,}
\author[p]{M.~Wurm,}
\author[i]{G.~Yang,}
\author[i]{M.~Yeh,}
\author[o]{E.~D.~Zimmerman,}
\author[k]{A.~Zummo,}

\affiliation[a]{Physics Department, University of California at Berkeley, Berkeley, CA 94720-7300}
\affiliation[b]{Lawrence Berkeley National Laboratory, 1 Cyclotron Road, Berkeley, CA 94720-8153, USA}
\affiliation[c]{Department of Physics and Astronomy, University of Pennsylvania, Philadelphia, PA 19104-6396}
\affiliation[d]{Department of Physics, Pennsylvania State University, University Park, PA 16802, USA}
\affiliation[e]{United States Military Academy, Department of Physics and Nuclear Engineering, West Point, NY 10996}
\affiliation[f]{Bartoszek Engineering, Aurora, IL 60506, USA}
\affiliation[g]{Lawrence Livermore National Laboratory, Livermore, CA 94550, USA}
\affiliation[h]{The Enrico Fermi Institute and Department of Physics, The University of Chicago, Chicago, IL 60637, USA}
\affiliation[i]{Brookhaven National Laboratory, Upton, New York 11973, USA}
\affiliation[j]{Boston University, Department of Physics, Boston, MA 02215, USA}
\affiliation[k]{Department of Physics and Astronomy, Rutgers, The State University of New Jersey, 136 Frelinghuysen Road, Piscataway, NJ 08854-8019 USA}
\affiliation[l]{Department of Physics and Astronomy, The University of Iowa, Iowa City, IA 52242, USA}
\affiliation[m]{Oak Ridge National Laboratory, 1 Bethel Valley Road, Oak Ridge, TN 37830}
\affiliation[n]{California State University, East Bay, Department of Physics, 25800 Carlos Bee Blvd, Hayward, CA 94542}
\affiliation[o]{University of Colorado at Boulder, Department of Physics, Boulder, CO 80309, USA}
\affiliation[p]{Johannes Gutenberg-Universit{\"a}t, Institute of Physics and EC PRISMA$^{++}$, Mainz, 55099 Mainz, Germany}
\affiliation[q]{Physics Department, Technische Universit{\"a}t M{\"u}nchen, 85748 Garching, Germany}
\affiliation[r]{Department of Physics, University of Oxford, Parks Rd, Oxford OX1 3PU, United Kingdom}
\affiliation[s]{Department of Physics, Erciyes University, 38030, Kayseri, Turkey}
\affiliation[t]{California State University, Stanislaus, Department of Physics, Turlock, CA 95382, USA}
\affiliation[u]{Department of Physics and Astronomy, University of California, Irvine, Irvine, CA 92697-4575, USA}
\affiliation[v]{Department of Physics and Astronomy, Iowa State University, Ames, Iowa 50011, USA}

\note{Corresponding author.}
\emailAdd{jeonsy@bu.edu}

%% file: biblio.bib
@article{SNO,
    author = "Ahmad, Q. R. and others",
    collaboration = "SNO",
    title = "{Direct evidence for neutrino flavor transformation from neutral current interactions in the Sudbury Neutrino Observatory}",
    eprint = "nucl-ex/0204008",
    archivePrefix = "arXiv",
    doi = "10.1103/PhysRevLett.89.011301",
    journal = "Phys. Rev. Lett.",
    volume = "89",
    pages = "011301",
    year = "2002"
}

@article{SK,
    author = "Fukuda, Y. and others",
    collaboration = "Super-Kamiokande",
    title = "{Evidence for oscillation of atmospheric neutrinos}",
    eprint = "hep-ex/9807003",
    archivePrefix = "arXiv",
    reportNumber = "BU-98-17, ICRR-REPORT-422-98-18, UCI-98-8, KEK-PREPRINT-98-95, LSU-HEPA-5-98, UMD-98-003, SBHEP-98-5, TKU-PAP-98-06, TIT-HPE-98-09",
    doi = "10.1103/PhysRevLett.81.1562",
    journal = "Phys. Rev. Lett.",
    volume = "81",
    pages = "1562--1567",
    year = "1998"
}

@article{BorexinoDirectional,
    author = "Agostini, M. and others",
    collaboration = "Borexino",
    title = "{First Directional Measurement of Sub-MeV Solar Neutrinos with Borexino}",
    eprint = "2112.11816",
    archivePrefix = "arXiv",
    primaryClass = "hep-ex",
    doi = "10.1103/PhysRevLett.128.091803",
    journal = "Phys. Rev. Lett.",
    volume = "128",
    number = "9",
    pages = "091803",
    year = "2022"
}

@article{MiniBooNE,
    author = "Aguilar-Arevalo, A. A. and others",
    collaboration = "MiniBooNE",
    title = "{Improved Search for $\bar \nu_\mu \rightarrow \bar \nu_e$ Oscillations in the MiniBooNE Experiment}",
    eprint = "1303.2588",
    archivePrefix = "arXiv",
    primaryClass = "hep-ex",
    reportNumber = "FERMILAB-PUB-13-066-AD-E-PPD, LA-UR-13-21523",
    doi = "10.1103/PhysRevLett.110.161801",
    journal = "Phys. Rev. Lett.",
    volume = "110",
    pages = "161801",
    year = "2013"
}

@article{LSND,
   title="{The extended-track event reconstruction for MiniBooNE}",
   volume={608},
   ISSN={0168-9002},
   url={http://dx.doi.org/10.1016/j.nima.2009.06.064},
   DOI={10.1016/j.nima.2009.06.064},
   number={1},
   journal={Nuclear Instruments and Methods in Physics Research Section A: Accelerators, Spectrometers, Detectors and Associated Equipment},
   publisher={Elsevier BV},
   author={Patterson, R.B. and Laird, E.M. and Liu, Y. and Meyers, P.D. and Stancu, I. and Tanaka, H.A.},
   year={2009},
   month=sep, pages={206–224}
}

@article{SNODirectional,
    title = "{Event-by-event direction reconstruction of solar neutrinos in a high light-yield liquid scintillator}",
    author = {Allega, A. and Anderson, M. R. and Andringa, S. and Antunes, J. and Askins, M. and Auty, D. J. and Bacon, A. and Baker, J. and Barros, N. and Bar\~ao, F. and Bayes, R. and Beier, E. W. and Bezerra, T. S. and Bialek, A. and Biller, S. D. and Blucher, E. and Caden, E. and Callaghan, E. J. and Chen, M. and Cheng, S. and Cleveland, B. and Cookman, D. and Corning, J. and Cox, M. A. and Dehghani, R. and Deloye, J. and Depatie, M. M. and Di Lodovico, F. and Dittmer, J. and Dixon, K. H. and Falk, E. and Fatemighomi, N. and Ford, R. and Gaur, A. and Gonz\'alez-Reina, O. I. and Gooding, D. and Grant, C. and Grove, J. and Hall, S. and Hallin, A. L. and Heintzelman, W. J. and Helmer, R. L. and Hewitt, C. and Hreljac, B. and Howard, V. and Hu, J. and Hunt-Stokes, R. and Hussain, S. M. A. and In\'acio, A. S. and Jillings, C. J. and Kaluzienski, S. and Kaptanoglu, T. and Khaghani, P. and Khan, H. and Klein, J. R. and Kormos, L. L. and Krar, B. and Kraus, C. and Krauss, C. B. and Kroupov\'a, T. and Lake, C. and Lebanowski, L. and Lee, J. and Lefebvre, C. and Lin, Y. H. and Lozza, V. and Luo, M. and Maio, A. and Manecki, S. and Maneira, J. and Martin, R. D. and McCauley, N. and McDonald, A. B. and Mills, C. and Milton, G. and Morton-Blake, I. and Mubasher, M. and Molina Colina, A. and Morris, D. and Naugle, S. and Nolan, L. J. and O'Keeffe, H. M. and Orebi Gann, G. D. and Page, J. and Paleshi, K. and Parker, W. and Paton, J. and Peeters, S. J. M. and Pickard, L. and Ravi, P. and Reichold, A. and Riccetto, S. and Rigan, M. and Rose, J. and Rosero, R. and Rumleskie, J. and Semenec, I. and Skensved, P. and Smiley, M. and Smith, J. and Svoboda, R. and Tam, B. and Tseng, J. and Valder, S. and V\'azquez-J\'auregui, E. and Virtue, C. J. and Wang, J. and Ward, M. and Wilson, J. R. and Wilson, J. D. and Wright, A. and Yanez, J. P. and Yang, S. and Yeh, M. and Ye, Z. and Yu, S. and Zhang, Y. and Zuber, K. and Zummo, A.},
    collaboration = {The $\mathrm{SNO}+$ Collaboration},
    journal = {Phys. Rev. D},
    volume = {109},
    issue = {7},
    pages = {072002},
    numpages = {7},
    year = {2024},
    month = {Apr},
    publisher = {American Physical Society},
    doi = {10.1103/PhysRevD.109.072002},
    url = {https://link.aps.org/doi/10.1103/PhysRevD.109.072002}
}

@article{WbLS,
    author = {M. Yeh and S. Hans and W. Beriguete and R. Rosero and L. Hu and R.L. Hahn and M.V. Diwan and D.E. Jaffe and S.H. Kettell and L. Littenberg},
    title = "{A new water-based liquid scintillator and potential applications}",
    journal = {Nuclear Instruments and Methods in Physics Research Section A: Accelerators, Spectrometers, Detectors and Associated Equipment},
    volume = {660},
    number = {1},
    pages = {51-56},
    year = {2011},
    issn = {0168-9002},
    doi = {https://doi.org/10.1016/j.nima.2011.08.040},
    url = {https://www.sciencedirect.com/science/article/pii/S0168900211016615},
}

@article{CHESS1,
    author = "Caravaca, J. and Descamps, F.B. and Land, B.J. and Wallig, J. and Yeh, M. and Orebi Gann, G. D.",
    title = "{Experiment to demonstrate separation of Cherenkov and scintillation signals}",
    eprint = "1610.02029",
    archivePrefix = "arXiv",
    primaryClass = "physics.ins-det",
    doi = "10.1103/PhysRevC.95.055801",
    journal = "Phys. Rev. C",
    volume = "95",
    number = "5",
    pages = "055801",
    year = "2017"
}

@article{CHESS2,
    author = "Caravaca, J. and Land, B. J. and Yeh, M. and Orebi Gann, G. D.",
    title = "{Characterization of water-based liquid scintillator for Cherenkov and scintillation separation}",
    eprint = "2006.00173",
    archivePrefix = "arXiv",
    primaryClass = "physics.ins-det",
    doi = "10.1140/epjc/s10052-020-8418-4",
    journal = "Eur. Phys. J. C",
    volume = "80",
    number = "9",
    pages = "867",
    year = "2020"
}

@article{THEIA,
    author = "Askins, M. and others",
    collaboration = "Theia",
    title = "{THEIA: an advanced optical neutrino detector}",
    eprint = "1911.03501",
    archivePrefix = "arXiv",
    primaryClass = "physics.ins-det",
    doi = "10.1140/epjc/s10052-020-7977-8",
    journal = "Eur. Phys. J. C",
    volume = "80",
    number = "5",
    pages = "416",
    year = "2020"
}

@article{EosConcept,
    author = "Anderson, T. and others",
    title = "{Eos: conceptual design for a demonstrator of hybrid optical detector technology}",
    eprint = "2211.11969",
    archivePrefix = "arXiv",
    primaryClass = "physics.ins-det",
    doi = "10.1088/1748-0221/18/02/P02009",
    journal = "JINST",
    volume = "18",
    number = "02",
    pages = "P02009",
    year = "2023"
}

@article{EosDetector,
    title="{The Eos detector: a demonstrator of hybrid optical detector technology}",
    author={S. Arora and M. Askins and A. J. Bacon and Z. Bagdasarian and A. Baldoni and L. Bartoszek and M. Bergevin and Y. Bezawada and E. Blucher and J. Boissevain and R. Bonventre and E. J. Callaghan and D. F. Cowen and K. DeHolton and M. Diwan and M. Dubnowski and P. Englezos and S. Gadamsetty and C. Grant and B. Harris and M. R. Hebert and S. Jeon and T. Kaptanoglu and A. Katt and J. R. Klein and T. Kroupova and L. Lebanowski and S. Lynch and A. Mastbaum and C. Mauger and G. Mayers and M. Miller and J. Nachtman and S. Naugle and J. Newby and M. Newcomer and A. Nikolica and G. D. Orebi Gann and A. Phipps and L. Pickard and R. C. Pitelka and L. Ren and A. Rincon and R. Rosero and N. Rowe and H. J. Ryoo and J. Ryshkewitch and J. Saba and S. Schoppmann and J. Shen and M. Smiley and H. Song and H. Steiger and B. Tam and E. Tiras and W. H. To and M. R. Vagins and R. Van Berg and J. Wallig and G. Wendel and M. Wetstein and M. Wurm and G. Yang and M. Yeh and E. D. Zimmerman and A. Zummo},
    collaboration="Eos",
    year={2026},
    journal="arXiv: Instrumentation and Detectors",
    volume="{2607.20285}",
    doi={https://doi.org/10.48550/arXiv.2607.20285},
}

@article{EosWaterPerformance,
    title = {Performance of the Eos detector with water},
    author = {Arora, S. and Askins, M. and Bacon, A. J. and Bagdasarian, Z. and Baldoni, A. and Bartoszek, L. and Bergevin, M. and Bezawada, Y. and Blucher, E. and Boissevain, J. and Bonventre, R. and Callaghan, E. J. and Cowen, D. F. and DeHolton, K. and Diwan, M. and Dubnowski, M. and Englezos, P. and Gadamsetty, S. and Grant, C. and Harris, B. and Hebert, M. R. and Jeon, S. and Kaptanoglu, T. and Katt, A. and Klein, J. R. and Kroupov{\'a}, T. and Lebanowski, L. and Lynch, S. and Mastbaum, A. and Mauger, C. and Mayers, G. and Miller, M. and Nachtman, J. and Naugle, S. and Newby, J. and Newcomer, M. and Nikolica, A. and Orebi Gann, G. D. and Phipps, A. and Pickard, L. and Pitelka, R. C. and Ren, L. and Rincon, A. and Rosero, R. and Rowe, N. and Ryoo, H. J. and Ryshkewitch, J. and Saba, J. and Schoppmann, S. and Shen, J. and Smiley, M. and Song, H. and Steiger, H. and Tam, B. and Tiras, E. and To, W. H. and Vagins, M. R. and Van Berg, R. and Wallig, J. and Wendel, G. and Wetstein, M. and Wurm, M. and Yang, G. and Yeh, M. and Zimmerman, E. D. and Zummo, A.},
    journal = {Phys. Rev. D},
    volume = {114},
    issue = {5},
    pages = {052012},
    numpages = {34},
    year = {2026},
    month = {Sep},
    publisher = {American Physical Society},
    doi = {10.1103/7qkt-mnqz},
    url = {https://link.aps.org/doi/10.1103/7qkt-mnqz}
}

@misc{ratpac-two,
    author="Stan Seibert and others",
    howpublished="\url{https://ratpac.readthedocs.io/en/latest/}",
    title="{Ratpac-two User's Guide}",
    note="[Accessed Jan. 15, 2025]",
    year="2025"
}

@misc{pyvisa,
    author="{PyVISA}",
    title="{PyVISA: Control your instruments with Python}",
    howpublished="\url{https://pyvisa.readthedocs.io/en/latest/}"
}

@misc{ni-visa,
    author="{National Instruments}",
    title="{NI-VISA}",
    howpublished="\url{https://www.ni.com/en/support/downloads/drivers/download.ni-visa.html}",
}

@article{GEANT4,
    author = "Agostinelli, S. and others",
    collaboration = "GEANT4",
    title = "{GEANT4--a simulation toolkit}",
    reportNumber = "SLAC-PUB-9350, FERMILAB-PUB-03-339, CERN-IT-2002-003",
    doi = "10.1016/S0168-9002(03)01368-8",
    journal = "Nucl. Instrum. Meth. A",
    volume = "506",
    pages = "250--303",
    year = "2003"
}

@misc{EZ,
    author="{Eckert \& Ziegler}",
    howpublished="\url{https://ezag.com}"
}

@misc{kuraray,
    author="{Kuraray}",
    title="{Scintillating Fiber (plastic optical fiber)}",
    howpublished="\url{https://methacrylate.kuraray.com/en/products/psf/scintillating-fiber/}"
}

@misc{broadcom,
    author="{Broadcom}",
    title="{AFBR-S4N44C013 NUV-HD Single Silicon Photo Multiplier}",
    howpublished="\url{https://docs.broadcom.com/doc/AFBR-S4N44C013-DS}"
}

@misc{TungstenAlloy,
    author="{Eagle Alloys}",
    title="{Tungsten Alloys}",
    howpublished="\url{https://www.eaglealloys.com/wp-content/uploads/2017/05/EA-Tungsten-Alloy-Data-Sheet.pdf}",
}

@misc{NNDC_ENSDF,
    author       = {{National Nuclear Data Center}},
    title        = {{Evaluated Nuclear Structure Data File (ENSDF)}},
    organization = {Brookhaven National Laboratory},
    doi          = "10.18139/nndc.ensdf/1845010",
    url          = {https://www.nndc.bnl.gov/ensdf/},
    note         = {Accessed September 25, 2026}
}

@misc{NIST,
    author       = {M.J. Berger and J.S. Coursey and M.A. Zucker and J. Chang},
    title        = {{Stopping-Power \& Range Tables for Electrons, Protons, and Helium Ions}},
    organization = {National Institute of Standards and Technology},
    doi          = "10.18434/T4NC7P",
    url          = {https://www.nist.gov/pml/stopping-power-range-tables-electrons-protons-and-helium-ions},
    note         = {Accessed September 25, 2026}
}
